\documentclass[11pt,a4paper]{article}

\usepackage[T1]{fontenc}
\usepackage[utf8]{inputenc}
\usepackage{amsmath,amssymb}
\usepackage{graphicx}
\usepackage[colorlinks=true,linkcolor=blue,citecolor=blue,urlcolor=blue]{hyperref}
\usepackage[margin=2.5cm]{geometry}
\usepackage[protrusion=false,expansion=false]{microtype}
\usepackage{setspace}
\usepackage{fancyhdr}
\usepackage{cite}

\newcommand{\calE}{\mathcal{E}}
\newcommand{\Lie}{\mathcal{L}}
\newcommand{\bms}{\mathrm{BMS}}

\begin{document}

\title{\textbf{Hall viscosity of Carrollian fluids:\\ a spin-connection origin and its dynamics}}

\author{
  Sangheon Yun\footnote{\texttt{sangheon.yun@gmail.com}}\\
  \small IndigoWave, Center for Quantum Spacetime, Sogang University,\\
\small 35 Baekbeom-ro, Mapo-gu, Seoul 04107, Republic of Korea
}

\date{}
\maketitle
\thispagestyle{fancy}

\begin{abstract}
We study the Hall viscosity $\eta_H$ of Carrollian fluids in 2+1 dimensions, asking which systems have one and what it does to their dynamics.
In electric Carrollian theories of spinless fields the stress tensor is pure pressure, and neither a shear nor a Hall viscosity is possible.
Fields with spin are different, because they couple to the temporal component of the spin connection, which is invariant under Carroll boosts.
The coupling is an analogue of the Wen--Zee term and leads to $\eta_H=\rho/2$, with $\rho$ the spin density, while the shear viscosity still vanishes.
The massive electric Carroll fermion is an explicit example, and black hole horizons in gravity with a dynamical $\theta$-term provide strongly coupled ones.
For the dynamics we start from the $c\to0$ limit of parity-violating relativistic hydrodynamics.
Depending on how the viscosities scale with $c$, either the flat-space spectrum is frozen and $\eta_H$ is visible only in the response to a time-dependent geometry, or $\eta_H$ rotates the momentum carried by the boost Goldstone field at the same order in gradients at which viscosity damps it.
In the second case stability bounds $\eta_H$ in terms of the other coefficients.
Supertranslations rule out this regime for a fluid whose energy flux vanishes exactly, unless an Ehresmann connection is present as well.
We construct an exactly Carroll-invariant system in which it is realized: a clock field provides the connection and shares the Carrollian energy with a thermal fluid of heavy particles.
With gyroscopic forces between the particles the ratio of Hall to shear viscosity can take any value, and simulations confirm the coefficients that we derive.
\end{abstract}

%=============================================================
\section{Introduction}
\label{sec:intro}
%=============================================================

When the speed of light is sent to zero, the Poincar\'e group contracts to the Carroll group \cite{LevyLeblond1965,SenGupta1966}.
The light cone closes up onto the time direction, and a particle with non-zero energy can no longer be set in motion by a boost.
The group has turned out to be a natural symmetry of null hypersurfaces.
In particular, the intrinsic geometry of a black hole horizon, or of the null infinity of an asymptotically flat spacetime, is a Carroll structure \cite{Duval2014a,Duval2014c,Hartong2015,Ciambelli2019CS}, and the conformal isometries of null infinity in four dimensions form the Bondi--Metzner--Sachs group $\bms_4$ \cite{Duval2014c}.
This observation underlies the Carrollian approach to flat-space holography \cite{Ciambelli2018b,Donnay2022,Bagchi2022}; see \cite{Bagchi2025review} for a review.

Fluids with Carroll symmetry were first obtained as $c\to0$ limits of relativistic hydrodynamics \cite{Ciambelli2018a,Ciambelli2018b,deBoer2018}, and more recently from systematic expansions in small $c$ \cite{Kolekar2024}.
They also appear on black hole horizons, where the Raychaudhuri and Damour equations can be read as Carrollian conservation laws \cite{Damour1978,PriceThorne1986,DonnayMarteau2019,FreidelJaiakson2023,RedondoYuste2023,CiambelliLehner2023}.
Poovuttikul and Sybesma \cite{Poovuttikul2020} analyzed first-order Carrollian fluids and their linear stability, as part of a wider effort to understand fluids without Lorentz symmetry \cite{deBoer2020,Novak2020}.
In a different approach, Armas and Have \cite{ArmasHave2024} describe Carrollian fluids in terms of a spontaneously broken boost symmetry with an explicit boost Goldstone field, and the realization of this field on null hypersurfaces was examined in \cite{Have2026}.
There are applications to boost-invariant flows in heavy-ion collisions \cite{Bagchi2023,Kolekar2024,Shukla2026}, and a kinetic theory has been developed as well \cite{Chabirand2026}.

In two space dimensions there is one more transport coefficient to consider.
Contracting the shear with the antisymmetric tensor $\epsilon^{ij}$ gives another symmetric traceless tensor, so the viscous stress may contain a parity-odd term, the Hall (or odd) viscosity $\eta_H$ \cite{Avron1995,Avron1998,Read2009,ReadRezayi2011,NicolisSon2011}.
For relativistic fluids this coefficient was classified in \cite{Jensen2012} (see also \cite{Banerjee2012}) and computed holographically in \cite{SaremiSon2012}.
On the Carrollian side, Ciambelli et al.\ kept it in their $c\to0$ analysis and found that it enters both levels of the viscous stress \cite{Ciambelli2018a}, and Zhao and Wang found a Hall-viscosity term in the membrane fluid of black holes in Chern--Simons-modified gravity \cite{ZhaoWang2016}.
Hall-type motion is known for single Carroll particles too, for instance on the horizon of a Kerr--Newman black hole \cite{Marsot2023,Marsot2022}.
Apart from these results, the study of Carrollian transport has concentrated on the parity-even sector.
To our knowledge it has not been discussed which Carrollian systems actually have a Hall viscosity, or what it does to the dynamics of a Carrollian fluid.
These are the questions we address here, at first order in derivatives and in 2+1 dimensions.
This is the lowest dimension in which $\eta_H$ exists, and also the dimension of the horizons and of the null infinity of four-dimensional spacetimes.
(The group $\bms_3$, on the other hand, governs two-dimensional null boundaries, whose fluids have a single spatial dimension \cite{Barnich2007,Duval2014c,Campoleoni2019}.)

The answer to the first question turns out to be more restrictive than for relativistic or Galilean matter.
In electric Carrollian theories of spinless fields the spatial metric enters the action only through the volume form.
The stress tensor is then pure pressure, as had been noticed for particular theories in \cite{deBoer2021,deBoer2023}, and both $\eta$ and $\eta_H$ vanish.
Fields with spin avoid this conclusion.
They couple to the temporal component of the spin connection, which is invariant under Carroll boosts \cite{Bergshoeff2017}, and a state with spin density $\rho$ responds to a strain through a Carrollian analogue of the Wen--Zee term \cite{WenZee1992}.
We find $\eta_H=\rho/2$ and $\eta=0$.
The size of $\eta_H$ is the one familiar from quantum Hall fluids and paired superfluids \cite{Read2009,ReadRezayi2011,Hoyos2014}, and the massive electric Carroll fermion provides an explicit example.

To address the second question we take the $c\to0$ limit of parity-violating hydrodynamics \cite{Ciambelli2018a,Jensen2012}, keeping the boost Goldstone field explicit.
What one obtains depends on how the viscosities scale with $c$.
In one regime, which we call scaling A and which agrees at linear order with the thermal branch of \cite{ArmasHave2024}, the flat-space spectrum is frozen, and $\eta_H$ shows up only when the geometry depends on time, for example as a normal-stress difference.
In the other, scaling B, a constraint forbids a sustained strain of the geometry, and the viscosities act on the Goldstone momentum instead.
Here $\eta_H$ rotates the polarization of the momentum at the same order in gradients at which $\eta$ damps it, and stability requires the bound \eqref{eq:stability}.

There is a difficulty with scaling B, however.
If the energy flux vanishes exactly, as local Carroll boosts require, the energy density is conserved at every point and the theory is invariant under all supertranslations $t\to t+f(\mathbf{x})$.
We show that this symmetry forces the viscosities of scaling B to vanish, unless the fluid carries an additional structure, namely an Ehresmann connection.
In the $c\to0$ limit such a connection is left over from the relativistic metric.
One would like to know whether it can also arise within a theory that has exact Carroll symmetry from the start, and to settle this we construct a model in which the connection is dynamical.
The model consists of a scalar field, which plays the role of a local clock, and of an ordinary fluid that evolves in the time shown by this clock.
The particles of the fluid carry an adjustable fraction of the Carrollian energy.
They slow the clock down where they are dense, and in turn feel a force from it.
We show that such a fluid obeys the equations of scaling B if its particles are heavy and its momentum still relaxes at a finite rate, since its speed of sound then goes to zero, just as it does in the Carroll limit of a relativistic fluid.
We also give a microscopic example with gyroscopic pair forces, for which $\eta_H/\eta_C$ can take any value, and check the coefficients by simulation.

The paper is organized as follows.
In Section~\ref{sec:geometry} we review Carroll structures and ideal Carrollian fluids, and in Section~\ref{sec:first} we discuss first-order transport, entropy production and the normal stresses caused by $\eta_H$.
Section~\ref{sec:spin} contains the no-go result for spinless fields, the derivation of $\eta_H=\rho/2$ and the examples.
The $c\to0$ limit is taken in Section~\ref{sec:limit}, where scalings A and B are defined.
Section~\ref{sec:linear} deals with their linear spectra, the Kubo formulas and the stability bound, and then with the restrictions that supertranslations and causality place on scaling B.
The Carroll-invariant model is presented in Section~\ref{sec:model}.
In Section~\ref{sec:holo} we turn to horizons and conformal fluids, and we conclude in Section~\ref{sec:conclusions}.
Appendix~\ref{app:limit} collects the kinematics of the $c\to0$ limit, and derivations and simulation details for the model can be found in Appendix~\ref{app:model}.

We set $\hbar=k_B=1$, except where they are restored in Sections~\ref{sec:spin} and~\ref{sec:holo}, and keep $c$ explicit except in Section~\ref{subsec:membrane}.
In an oriented orthonormal frame $\epsilon^{12}=-\epsilon^{21}=1$, and $A_{(ij)}=\tfrac12(A_{ij}+A_{ji})$.

%=============================================================
\section{Carroll structures and ideal fluids}
\label{sec:geometry}
%=============================================================

\subsection{Geometry}

A Carroll structure on a three-manifold consists of a nowhere-vanishing vector field $v^\mu$ and a degenerate symmetric tensor $h_{\mu\nu}$ of signature $(0,+,+)$ whose kernel is spanned by $v^\mu$ \cite{Duval2014a,Hartong2015},
\begin{equation}
  h_{\mu\nu}v^\nu = 0 .
\end{equation}
To project onto space one needs in addition an Ehresmann connection, that is, a one-form $\tau_\mu$ with $\tau_\mu v^\mu = 1$.
It is not unique: Carroll boosts act on it as $\tau_\mu\to\tau_\mu+\lambda_\mu$ with $v^\mu\lambda_\mu=0$ \cite{Hartong2015,Ciambelli2019CS}, and it is this freedom that the Goldstone field introduced below parametrizes.
Given $\tau_\mu$, there is a unique symmetric $h^{\mu\nu}$ with $h^{\mu\nu}\tau_\nu=0$ and
\begin{equation}
\label{eq:completeness}
  h^{\mu\rho}h_{\rho\nu} + v^\mu\tau_\nu = \delta^\mu_\nu .
\end{equation}

The extrinsic geometry of the structure is described by
\begin{equation}
\label{eq:K}
  K_{\mu\nu} = \tfrac12\,\Lie_v h_{\mu\nu},
\end{equation}
which is transverse, $K_{\mu\nu}v^\nu=0$, and boost invariant, since it depends only on $(v,h)$.
Its trace $\theta = h^{\mu\nu}K_{\mu\nu}$ is the expansion.
Because $K_{\mu\nu}$ is transverse, $\theta$ does not depend on the choice of $\tau_\mu$.
The traceless part
\begin{equation}
\label{eq:shear}
  \sigma_{\mu\nu} = K_{\mu\nu} - \tfrac12\,\theta\,h_{\mu\nu}
\end{equation}
is the shear.
If the manifold is a null hypersurface in a Lorentzian spacetime, $\theta$ and $\sigma_{\mu\nu}$ are the expansion and shear of its null generators.
In adapted coordinates with $v=\partial_t$, $\tau=dt$ and $h=a_{ij}(t,x)\,dx^i dx^j$ one has $K_{ij}=\tfrac12\partial_t a_{ij}$, which is the Carrollian strain rate of \cite{Ciambelli2018a}.
In two spatial dimensions the shear has two independent components, $\sigma_{11}=-\sigma_{22}$ and $\sigma_{12}$ in an orthonormal frame.

It is useful to recall the flat-space Carroll algebra.
With $H=\partial_t$, $P_i=\partial_i$, counter-clockwise rotations $J=x^1\partial_2-x^2\partial_1$ and boosts $C_i=x_i\partial_t$, the non-vanishing brackets of these vector fields are
\begin{equation}
\label{eq:algebra}
  [J,P_i]=-\epsilon_{ij}P_j,\qquad [J,C_i]=-\epsilon_{ij}C_j,\qquad
  [C_i,P_j]=-\delta_{ij}H .
\end{equation}
Boosts commute with $H$ but not with translations, so the energy is boost invariant while the momentum shifts by an amount proportional to the energy.
In the Galilei algebra it is the other way around, $[G_i,H]=-P_i$, and boosts commute with translations.
The ultra-locality of Carrollian dynamics can be traced back to this difference.

\subsection{Ideal fluid}

Armas and Have \cite{ArmasHave2024} promote the boost freedom of $\tau_\mu$ to a field, the boost Goldstone $\vartheta^\mu$, which combines with the Ehresmann connection into the boost-invariant one-form $\hat\tau_\mu=\tau_\mu+h_{\mu\nu}\vartheta^\nu$.
The Goldstone equation then has two branches.
Either the spatial fluid velocity $\vec u$ vanishes, or $\calE+P=0$, where $\calE$ is the energy density and $P$ the pressure.
We refer to these as the thermal and the moving branch.
The $c\to0$ limit of a relativistic fluid lies on the thermal branch, on which the fluid is at rest with respect to $v^\mu$ and its energy--momentum tensor is \cite{ArmasHave2024}
\begin{equation}
\label{eq:Tideal}
  T^\mu{}_\nu = -(\calE+P)\,v^\mu\hat\tau_\nu + P\,\delta^\mu_\nu .
\end{equation}
(Armas and Have use $v^\mu\tau_\mu=-1$, so their $v^\mu$ is minus ours.)
In adapted coordinates on a flat background the momentum density is $\pi_i\equiv T^t{}_i=(\calE+P)\,\beta_i$ with $\beta_i\equiv-\vartheta_i$.
The field $\beta_i$ is the Carrollian ``inverse velocity'' of \cite{Ciambelli2018a}, since in the $c\to0$ limit the velocity of the relativistic fluid behaves as $v^i=c^2\beta^i$ (Section~\ref{sec:limit}).
We will loosely call $\pi_i$ the Goldstone momentum.

At this order there is no energy flux, and to linear order in perturbations the conservation equations read \cite{Ciambelli2018a,ArmasHave2024}
\begin{align}
\label{eq:energy}
  \partial_t\calE + (\calE+P)\,\theta &= 0, \\
\label{eq:momentum_ideal}
  \partial_t\pi_i + \partial_i P &= 0 .
\end{align}
Here and below we take the Ehresmann connection to be closed, so that the acceleration terms of \cite{Ciambelli2018a} are absent.
Energy is thus not transported.
The energy density at a given point changes only through the expansion of the geometry, and on a static background both it and the pressure are frozen.
A pressure gradient then keeps pushing momentum without any restoring force, so that equilibrium requires a uniform pressure, and there is no sound mode \cite{Poovuttikul2020}.
This is the hydrodynamic form of ultra-locality.
In the relativistic parent theory the speed of sound is proportional to $c$ and disappears in the limit.

%=============================================================
\section{First-order transport}
\label{sec:first}
%=============================================================

\subsection{Constitutive relations}

At first order in derivatives the ideal fluid is corrected by a viscous stress $\Pi^{ij}$ and a heat current $Q^i$.
In two spatial dimensions rotational invariance allows
\begin{align}
\label{eq:Pi_even}
  \Pi^{ij} &= -\zeta\,\theta\,h^{ij} - 2\eta\,\sigma^{ij} + 2\eta_H\,\epsilon^{ik}\sigma_k{}^j , \\
\label{eq:Q_even}
  Q^i &= -\kappa\,X^i-\kappa_H\,\epsilon^{ij}X_j,\qquad X_i\equiv\partial_iT+T\left(\varphi_i+\gamma_i\right).
\end{align}
The thermal force $X_i$ is taken from \cite{Ciambelli2018a}, where $\varphi_i$ is the inertial acceleration of the frame, which vanishes for the closed connection used here, and $\gamma_i=\partial_t\beta_i$ is the acceleration of the Goldstone field.
For an uncharged fluid at rest these are all the first-order terms linear in $K_{ij}$ and $X_i$.
In particular there is no cross coefficient between $\theta$ and $X_i$, because in an isotropic medium a scalar flux cannot respond to a vector force \cite{deGroot1962}.

The coefficients $\eta$, $\zeta$ and $\kappa$ are the shear viscosity, the bulk viscosity and the thermal conductivity, while the Hall viscosity $\eta_H$ and the thermal Hall conductivity $\kappa_H$ multiply terms that are odd under reflections.
The Hall stress is special to two dimensions, where the product $\epsilon\sigma$ of $\epsilon$ with a symmetric traceless $\sigma$ is again symmetric and traceless.
For $\sigma=\begin{pmatrix}a&b\\ b&-a\end{pmatrix}$ one finds $\epsilon\sigma=\begin{pmatrix}b&-a\\ -a&-b\end{pmatrix}$, which is the shear rotated by $45^\circ$, and
\begin{equation}
\label{eq:Pi_H}
  \Pi_H^{ij}\equiv2\eta_H\,\epsilon^{ik}\sigma_k{}^j=\eta_H\left(\epsilon^{ik}\sigma_k{}^j + \epsilon^{jk}\sigma_k{}^i\right).
\end{equation}
Reversing the orientation flips the signs of $\eta_H$ and $\kappa_H$.
These signs therefore only have a meaning relative to the choice $\epsilon^{12}=+1$, which we keep throughout.
The coefficient $\eta_H$ is the Carrollian counterpart of the Hall viscosity of quantum Hall fluids \cite{Avron1995,Read2009} and of relativistic parity-violating fluids \cite{Jensen2012}.

Whether there is a heat current at all depends on the framework.
In the thermal branch of \cite{ArmasHave2024} the Goldstone equation sets the energy flux to zero, and it also vanishes in the $c\to0$ limit of an uncharged fluid in the Landau frame.
In a general frame, a relativistic heat conductivity of the form $c^2\tilde\kappa+\kappa$ leaves the current \eqref{eq:Q_even} behind \cite{Ciambelli2018a}.
We include $Q^i$ in this section to show that its parity-odd part is non-dissipative as well, but we will not need it later.
Parity-odd hydrostatic terms are also possible.
We will meet one of them in Section~\ref{sec:limit}, a pressure proportional to the vorticity $\varpi=\epsilon^{ij}\partial_i\beta_j$ of the Goldstone field, which is the Carrollian image of the coefficient $\tilde\chi_\Omega$ of \cite{Jensen2012}, but we do not attempt a full classification.

\subsection{Entropy production}

At a point where $\beta_i=0$, but where $\gamma_i=\partial_t\beta_i$ need not vanish, these corrections turn the energy equation \eqref{eq:energy} into
\begin{equation}
\label{eq:energy_diss}
  \partial_t\calE + (\calE+P)\,\theta = -\Pi^{ij}K_{ij} - \nabla_i Q^i - 2\,Q^i\gamma_i ,
\end{equation}
where $\nabla_i$ is the covariant derivative of $a_{ij}$ on a slice.
The last term is the $c\to0$ limit of the heat-flux terms $-\nabla_\mu q^\mu-q^\mu a_\mu$ of the relativistic energy equation, with $a_\mu$ the acceleration.
Its factor of two arises because the time component $q^t$, which is fixed by $u_\mu q^\mu=0$, is proportional to $\beta_iq^i$, so that $\partial_tq^t$ contributes one $\gamma_iQ^i$ and the acceleration term contributes another.
Terms proportional to $\beta_i$ itself \cite[Eq.~(3.88)]{Ciambelli2018a} play no role here.
The entropy current is the limit of $s\,u^\mu+q^\mu/T$ and has components $S^t=s+\beta_iQ^i/T$ and $S^i=Q^i/T$.
With $T\,ds = d\calE$ and $\calE+P=Ts$, equation \eqref{eq:energy_diss} gives
\begin{equation}
\label{eq:entropy_general}
  \nabla_\mu S^\mu = -\frac{\Pi^{ij}K_{ij}}{T} - \frac{Q^i X_i}{T^2},
\end{equation}
in agreement with the limit of the relativistic entropy production \cite{Ciambelli2018a}.
The parity-odd terms drop out of this expression.
Indeed, the Hall stress is traceless and does not couple to $\theta$, and
\begin{equation}
\label{eq:hall_entropy}
  \Pi_H^{ij}\sigma_{ij} = 2\eta_H\,\mathrm{tr}\!\left(\epsilon\,\sigma^2\right) = 0
\end{equation}
because in two dimensions $\sigma^2$ is proportional to the unit matrix and $\epsilon$ is traceless.
In the same way $\epsilon^{ij}X_iX_j=0$.
We are left with
\begin{equation}
\label{eq:entropy}
  \nabla_\mu S^\mu = \frac{\zeta}{T}\,\theta^2 + \frac{2\eta}{T}\,\sigma_{ij}\sigma^{ij}
  + \frac{\kappa}{T^2}\,h^{ij}X_iX_j ,
\end{equation}
a sum of independent squares.
The second law therefore holds for all flows if and only if
\begin{equation}
\label{eq:positivity}
  \zeta\geq0,\qquad \eta\geq0,\qquad \kappa\geq0 ,
\end{equation}
which is the two-dimensional case of the analysis in \cite{Poovuttikul2020}.
It places no condition on $\eta_H$ or $\kappa_H$.

Discrete symmetries can still exclude the parity-odd coefficients.
These are odd under reflections and, by the Onsager relations, also under time reversal.
To see the latter, recall that the viscosity tensor obeys $\eta_{ijkl}(B)=\eta_{klij}(-B)$, where $B$ stands for whatever background breaks time reversal, and that $\eta_H$ is its part antisymmetric under the exchange $(ij)\leftrightarrow(kl)$ \cite{Avron1998}.
A non-zero $\eta_H$ thus requires both parity and time reversal to be broken, for example by a magnetic field, by an overall rotation, or by a parity-odd term in the underlying dynamics.

\subsection{Normal stresses under shear}
\label{subsec:normal}

A simple way to see the effect of $\eta_H$ is to shear the geometry.
Consider a Carroll structure whose spatial metric is sheared at a constant rate,
\begin{equation}
  a_{ij}(t) = \delta_{ij} + \dot\gamma\,t\,(\delta_{i1}\delta_{j2}+\delta_{i2}\delta_{j1}),
\end{equation}
so that at $t=0$ one has $\theta=0$, $\sigma_{12}=\dot\gamma/2$ and $\sigma_{11}=\sigma_{22}=0$.
(A gravitational wave passing through a horizon shears its null generators in a similar way, though not at a constant rate.)
The parity-even and parity-odd stresses are
\begin{equation}
\label{eq:normal_stress}
  \Pi^{12} = -\eta\,\dot\gamma,\qquad
  \Pi^{11} = -\Pi^{22} = \eta_H\,\dot\gamma .
\end{equation}
The shear viscosity resists the deformation with an off-diagonal stress.
The Hall viscosity, by contrast, gives no shear stress but a normal-stress difference $\Pi^{11}-\Pi^{22}=2\eta_H\dot\gamma$, so the two are easily told apart.
Odd-viscous fluids in two dimensions behave in the same way \cite{Avron1998,GaneshanAbanov2017}, except that here the ``flow'' is a deformation of the spatial geometry rather than a velocity field.

%=============================================================
\section{A spin-connection origin of the Hall viscosity}
\label{sec:spin}
%=============================================================

So far we have only seen that $\eta_H$ is allowed by symmetry.
We now ask which Carrollian systems have a non-zero Hall viscosity.
Electric Carrollian theories leave little room for one, since ultra-locality removes the gradient couplings through which ordinary matter feels a traceless strain.
As we will see, at first order in time derivatives only fields that carry spin can respond to a homogeneous shear.
Carrollian fluids with spin have been considered before in \cite{Shukla2026}, where ideal Carroll hydrodynamics with a spin current was obtained from the $c\to0$ limit and derivative corrections were left to future work.

\subsection{No shear or Hall viscosity without spin}
\label{subsec:nogo}

Relativistic field theories have two Carroll contractions, an electric and a magnetic one \cite{Henneaux2021}, and both keep the canonical term $\pi\dot\phi$ in the Hamiltonian action.
In the magnetic contraction the energy density contains spatial gradients but no momenta.
For a scalar this means that $\phi$ is frozen while its conjugate momentum grows linearly in time \cite{Henneaux2021}.
Since such a theory does not relax to a thermal state in any obvious way, we leave it aside.
In the electric contraction the energy density contains the momenta and possibly a potential, but no spatial gradients.
The Lagrangian then involves only derivatives along $v^\mu$, and every point of space evolves independently.
For spinless fields the action has the form
\begin{equation}
  S=\int dt\,d^2x\,\sqrt{h}\;\mathcal{L}\big(\phi,\,v^\mu\partial_\mu\phi\big),
\end{equation}
and the spatial metric enters only through the volume form.
The stress tensor is therefore
\begin{equation}
\label{eq:nogo}
  T^{ij}=\frac{2}{\sqrt h}\frac{\delta S}{\delta h_{ij}}=\mathcal{L}\,h^{ij},
\end{equation}
which is pure pressure as an operator identity.
A volume-preserving strain does not enter the action at all, so $\langle\mathcal{L}\rangle$ cannot respond to it.
The stress changes only through the explicit factor $h^{ij}$, but this is the static response of a pressure and contains no term proportional to $\partial_th_{ij}$.
We conclude that
\begin{equation}
  \eta=\eta_H=0 .
\end{equation}

For a single electric scalar the isotropy of the stress was noted in \cite{deBoer2021}, and electric theories built from one copy of a quantum-mechanical system at each point of space are discussed in \cite{deBoer2023}.
The argument above relies only on the form of the action.
It holds for any number of spinless fields, for arbitrary ultra-local interactions and in any state, without recourse to perturbation theory.
Nothing similar is true in Galilean or relativistic theories, where gradient terms couple even spinless matter to a traceless strain.

Two kinds of coupling are not covered by the argument, but they do not change the conclusion.
Non-minimal couplings to the spatial curvature, such as $f(\phi)R[h]$, involve spatial derivatives of the metric and drop out of the response to a homogeneous strain.
Terms of higher order in time derivatives, for instance quadratic in $K_{ij}$, contribute at order $\omega^2$ and hence neither to $\eta$ nor to $\eta_H$.
Our result is in line with the Carrollian kinetic theory of \cite{Chabirand2026}, which finds no evidence that anisotropic stresses signal dissipation.

\subsection{The temporal spin connection}
\label{subsec:omega}

Fields with spin are not covered either.
A field that carries a traceless tensor, such as a nematic order parameter, can couple directly to the shear \eqref{eq:shear}, with a response that depends on the model.
But there is also a minimal coupling, which every field with spin has, because its covariant time derivative contains the temporal component of the spin connection for spatial rotations,
\begin{equation}
\label{eq:omega_t}
  \omega_t=\tfrac12\,\epsilon^{ab}\,e_a{}^\mu\,\Lie_v e_{b\mu},
\end{equation}
where $e_{a\mu}$ is a spatial coframe with $h_{\mu\nu}=\delta^{ab}e_{a\mu}e_{b\nu}$ and $e_a{}^\mu$ the dual frame with $\tau_\mu e_a{}^\mu=0$.

We will need two properties of $\omega_t$.
The first is that it is invariant under Carroll boosts.
A boost $\tau_\mu\to\tau_\mu+\lambda_\mu$ shifts the dual frame by $-v^\mu\lambda_a$ with $\lambda_a=e_a{}^\nu\lambda_\nu$, but this shift drops out of \eqref{eq:omega_t} because $v^\mu\Lie_ve_{b\mu}=\Lie_v(v^\mu e_{b\mu})=0$.
The second is that under a local counter-clockwise rotation of the frame by an angle $\alpha$ it shifts by $-v^\mu\partial_\mu\alpha$, like the time component of a gauge field.
Both agree with the transformation rules of the rotation connection in Carroll gravity \cite{Bergshoeff2017}, where the connection expressed through the frame shifts under boosts only by a term proportional to $e^d{}_\mu K_{cd}$, whose contraction with $v^\mu$ vanishes.

To find the coupling and its sign, let $\hat S$ be the spin, that is, the generator of counter-clockwise rotations.
Its Berry term is $\hat S\dot\varphi$, where $\varphi$ is the angle conjugate to $\hat S$, measured from a fixed axis.
If the angle is measured from the frame vector $e_1$ instead, it becomes $\varphi'=\varphi-\alpha$, where $\alpha$ is the angle of the frame, and $\omega_t$ contains $-\dot\alpha$.
The covariant form of the Berry term is thus $\hat S(\dot\varphi'-\omega_t)$.
The spin couples as $-\omega_t\hat S$, and in a state with spin density $\rho=\langle\hat S\rangle$ the action contains
\begin{equation}
\label{eq:WZ}
  S\supset-\int dt\,d^2x\,\sqrt h\;\rho\;\omega_t .
\end{equation}
Under a local rotation this term changes by $-\int\alpha\,\partial_t(\sqrt h\rho)$, up to a boundary term, so it is invariant as long as the spin per unit coordinate area, $\sqrt h\rho$, is constant in time.
This is the case whenever the interactions conserve spin, because an ultra-local theory has no spin current.

It is instructive to compare this with the Galilean case.
There the temporal spin connection shifts under time-dependent spatial diffeomorphisms $\xi^k(t,\mathbf{x})$, which include local Galilean boosts, by a term proportional to $\epsilon^{ij}\partial_i(g_{jk}\dot\xi^k)$.
The Wen--Zee coupling \cite{WenZee1992} of quantum Hall effective theories must therefore be built from a corrected connection that involves the magnetic field and the mass, $\omega_t-B/2m$ in the normalization of \eqref{eq:omega_t} \cite{Hoyos2014}.
In a Carroll geometry the boosts act on the Ehresmann connection and leave the spatial frame alone, and no such correction is needed.

\subsection{Hall response}
\label{subsec:spinresponse}

To read off the viscosities we consider a homogeneous strain $h_{ij}(t)$ around flat space, so that the spatial metric is $\delta_{ij}+h_{ij}$, and use the symmetric coframe $e=(1+h)^{1/2}$.
Expanding \eqref{eq:omega_t} to second order gives
\begin{equation}
\label{eq:omega_expand}
  \omega_t=\tfrac18\left(h_{xy}\,\partial_th_{xx}-h_{xx}\,\partial_th_{xy}
  +h_{yy}\,\partial_th_{xy}-h_{xy}\,\partial_th_{yy}\right)+O(h^3),
\end{equation}
and varying \eqref{eq:WZ} with respect to $h_{ij}$ yields, at linear order,
\begin{equation}
  \delta\langle T^{xx}\rangle=-\delta\langle T^{yy}\rangle=\frac{\rho}{2}\,\partial_th_{xy},
  \qquad
  \delta\langle T^{xy}\rangle=-\frac{\rho}{4}\,\partial_t\left(h_{xx}-h_{yy}\right).
\end{equation}
Comparing with \eqref{eq:Pi_H} we find
\begin{equation}
\label{eq:etaH_spin}
  \eta_H=\frac{\rho}{2},\qquad \eta=0 .
\end{equation}
In an electric Carrollian theory the minimal spin coupling thus produces a purely odd response to shear, without any dissipative part.
Since $\rho$ and $\eta_H$ are defined with the same $\epsilon^{ab}$, this relation does not depend on the orientation, and a counter-clockwise spin density gives $\eta_H>0$.

As an independent check of the sign we have looked at a classical rotor, a point mass constrained to the curve $(\delta_{ij}+h_{ij})x^ix^j=R^2$.
In a slowly sheared geometry its time-averaged stress gives $\eta_H=\ell/2$ per rotor, where $\ell$ is the angular momentum, and its Lagrangian averaged over the fast rotation indeed contains $-\ell\,\omega_t$.

Note that in varying \eqref{eq:WZ} we have kept $\sqrt h\rho$ fixed rather than $\rho$ itself.
Each site of an ultra-local theory keeps its spin, so this is the quantity that does not respond to the strain; it is also the one that gauge invariance requires to be constant.
Had we kept $\rho$ fixed, the stress would depend on the choice of coframe.
For the symmetric coframe the two prescriptions agree at linear order, because $\omega_t$ starts at second order in $h$.
But a coframe rotated by an angle $\alpha(h)$ adds $-\partial_t\alpha$ to $\omega_t$, and this starts at linear order.
With $\sqrt h\rho$ fixed the additional term is a total derivative and the stress is unchanged.

\subsection{Examples}
\label{subsec:spinexample}

The simplest example is a Carrollian paramagnet, in which independent spin-$\tfrac12$ moments at density $n_s$ have the Hamiltonian density $-n_sB\,\sigma_z$.
Here $\tfrac12\hbar\sigma_z$ generates counter-clockwise rotations, and the field $B$ breaks parity and time reversal.
In thermal equilibrium $\rho=\tfrac12 n_s\hbar\tanh(B/k_BT)$, so
\begin{equation}
  \eta_H=\frac{n_s\hbar}{4}\tanh\frac{B}{k_BT},
\end{equation}
which vanishes when the field is switched off, as it must.
Like all thermodynamic quantities of an ultra-local theory, it is proportional to the density of sites.

The same mechanism is at work in a Carrollian field theory.
The electric Carroll limit of the Dirac action on a curved background keeps only the derivative along $v^\mu$, and with it $\omega_t$ \cite{Bergshoeff2017,Bergshoeff2023}.
For a two-component spinor in 2+1 dimensions the coupling is $-\omega_t\,\psi^\dagger\tfrac12\hbar\sigma_z\psi$, as in \eqref{eq:WZ}.
The mass term contributes a Hamiltonian density $m\,\psi^\dagger\sigma_z\psi$, where $m$ is an energy that can have either sign; it breaks parity and polarizes the spin.
At zero chemical potential each site carries a mean spin $-\tfrac12\hbar\tanh(m/2k_BT)$, and we obtain
\begin{equation}
\label{eq:etaH_fermion}
  \eta_H=-\frac{n_s\hbar}{4}\tanh\frac{m}{2k_BT},
\end{equation}
where the density of sites $n_s$ acts as an ultraviolet cutoff.
This stays finite as $T\to0$, where the lower level is filled.
There is no conflict with the argument that gapped relativistic theories have no Hall viscosity in a Lorentz-invariant vacuum \cite{Geracie2014}, since Lorentz invariance is lost in the Carroll limit.
One should keep in mind that the flat-space action does not by itself fix the spin of the fermion.
As noted in \cite{Bagchi2023magic} for a similar action in 3+1 dimensions, it is rotation invariant whether the field is assigned spin $\tfrac12$ or spin $0$.
In 2+1 dimensions the two choices differ in the coupling to $\omega_t$, and only a field with spin has a Hall viscosity.

Both examples are microscopic, but neither has momentum dynamics of its own or any dissipation.
In them $\eta_H$ is the coefficient of the stress response to a time-dependent spatial geometry, as in \eqref{eq:normal_stress} and in the Kubo formula \eqref{eq:kubo} below, and in the language of Section~\ref{sec:limit} they are instances of scaling A.

\subsection{Comparison with quantum Hall fluids}
\label{subsec:qh}

The quadratic expansion \eqref{eq:omega_expand} coincides with that of the Wen--Zee term in the effective theory of quantum Hall states \cite{Hoyos2014}, with $\rho$ in the role of $kB/2\pi$ and up to the sign of the coupling.
That the Hall viscosity equals half the intrinsic angular-momentum density is also known from quantum Hall states and paired superfluids, where $\rho$ is the orbital spin density \cite{Read2009,ReadRezayi2011,Hoyos2014}.
(Sign conventions differ between these references, and only the magnitudes should be compared.)
The shear viscosity, however, vanishes for a different reason.
In a quantum Hall fluid this is due to the gap, whereas here it follows from ultra-locality and holds at any temperature.

More care is needed when comparing with the effective theory of Nicolis and Son \cite{NicolisSon2011}, because their coefficient, half the angular-momentum density $\ell$, corresponds to $\eta_H=-\ell/2$ in our convention.
The point is that the two coefficients describe different responses.
When $\rho$ is not uniform, \eqref{eq:WZ} gives a momentum density $\tfrac12\epsilon^{ij}\partial_j\rho$ with total angular momentum $\int d^2x\,\rho$, and the theory of Nicolis and Son has the same term with $\ell$ in place of $\rho$.
Their fields are scalars, however, and their parity-odd Lagrangian, which is proportional to $\epsilon^{\mu\nu\rho}J_\mu\partial_\nu J_\rho$ with $J^\mu$ the particle current, vanishes identically for a fluid at rest in a homogeneous time-dependent metric.
The metric response that defines our $\eta_H$ is therefore zero in their theory.
Their Hall viscosity appears when, for $\ell$ proportional to the particle density, the extra momentum density is absorbed into the stress tensor.
This shifts the Hall stress by $-\ell\,(\epsilon\sigma)^{ij}$, with $\sigma$ the shear of the flow, and takes $\eta_H$ from $0$ to $-\ell/2$.
If the same redefinition is applied to spins that are carried along by a flow and couple only to the geometry, it takes $\eta_H$ from $\rho/2$ to $0$, as it must, since such spins exert no force on the flow.
Our $\eta_H$ is the response of the stress tensor to the spatial metric before any such redefinition, and \eqref{eq:etaH_spin} should not be read as a coefficient in the equations of motion of a flow.

%=============================================================
\section{The \texorpdfstring{$c\to0$}{c->0} limit of parity-violating hydrodynamics}
\label{sec:limit}
%=============================================================

We now turn from the microscopic origin of $\eta_H$ to its role in the dynamics, and take relativistic hydrodynamics as our starting point.
That a Hall term survives the Carroll limit was already noted by Ciambelli et al.\ \cite[Eqs.~(3.10) and (3.104)]{Ciambelli2018a}, who found that a Hall coefficient of the form $\zeta_{\rm H}=\zeta^{\rm C}_{\rm H}/c^2+\tilde\zeta_{\rm H}$ contributes to both levels of the Carrollian viscous stress.
We repeat the limit here for three reasons: we want to have the Goldstone gradients at the second level in explicit form, we want to keep the vorticity-dependent pressure of the parity-violating theory, and we want to compare with the framework of \cite{ArmasHave2024}.

For an uncharged fluid in the Landau frame, Jensen et al.\ \cite{Jensen2012} write
\begin{equation}
\label{eq:jensen}
  T^{\mu\nu}=\calE\,u^\mu u^\nu+\left(P-\zeta\nabla\!\cdot u-\tilde\chi_\Omega\,\Omega\right)
  \Delta^{\mu\nu}-\eta\,\sigma^{\mu\nu}-\tilde\eta\,\tilde\sigma^{\mu\nu},
\end{equation}
with $\Delta^{\mu\nu}=g^{\mu\nu}+u^\mu u^\nu$, $\sigma^{\mu\nu}=\Delta^{\mu\alpha}\Delta^{\nu\beta}(\nabla_\alpha u_\beta+\nabla_\beta u_\alpha - \Delta_{\alpha\beta}\nabla\!\cdot u)$, $\tilde\sigma^{\mu\nu}=\tfrac12(\epsilon^{\mu\alpha\beta}u_\alpha\sigma_\beta{}^\nu + \epsilon^{\nu\alpha\beta}u_\alpha\sigma_\beta{}^\mu)$ and $\Omega=-\epsilon^{\mu\nu\rho}u_\mu\nabla_\nu u_\rho$.
The Hall viscosity $\tilde\eta$ is dissipationless, and $\tilde\chi_\Omega$ is a thermodynamic coefficient fixed by the equilibrium partition function \cite{Jensen2012}.
(The opposite limit, $c\to\infty$, was worked out in \cite{KaminskiMoroz2014}.)
We place this fluid on the background
\begin{equation}
  ds^2=-c^2dt^2+a_{ij}(t,x)\,dx^idx^j,\qquad a_{ij}=\delta_{ij}+h_{ij},
\end{equation}
whose $c\to0$ limit is the Carroll structure of Section~\ref{sec:geometry} with $K_{ij}=\tfrac12\partial_th_{ij}$.
Following \cite{Ciambelli2018a}, we let the fluid velocity scale as $v^i=c^2\beta^i$, and we linearize in $h_{ij}$, $\beta_i$ and the temperature perturbation $\delta T$ around a fluid at rest on flat space.
A direct computation, outlined in Appendix~\ref{app:limit}, gives
\begin{align}
\label{eq:limit_kin}
  \nabla\!\cdot u&=\frac1c\left(\theta+c^2\,\partial_k\beta^k\right),\qquad
  \Omega=c\,\varpi,\qquad
  \sigma^{ij}=\frac2c\left(\sigma^{ij}_K+c^2\,\sigma^{ij}_\beta\right),\qquad
  \tilde\sigma^{ij}=\left(\epsilon\,\sigma\right)^{ij},
\end{align}
where $\sigma_K$ is the shear of the Carroll structure \eqref{eq:shear}, $\sigma^{ij}_\beta=\partial^{(i}\beta^{j)}-\tfrac12\delta^{ij}\partial_k\beta^k$ is the shear of the Goldstone field, and $\varpi=\epsilon^{ij}\partial_i\beta_j$ its vorticity.
The momentum density is $T^t{}_i=(\calE+P)\beta_i$, the energy flux is of order $c^2$, and the spatial stress reads
\begin{equation}
\label{eq:limit_stress}
  T^{ij}=P\,a^{ij}-\frac{2\eta}{c}\,\Sigma^{ij}
  -\frac{2\tilde\eta}{c}\,(\epsilon\Sigma)^{ij}
  -\frac{\zeta}{c}\left(\theta+c^2\partial_k\beta^k\right)\delta^{ij}
  -c\,\tilde\chi_\Omega\,\varpi\,\delta^{ij},
  \qquad \Sigma\equiv\sigma_K+c^2\sigma_\beta .
\end{equation}

In two spatial dimensions the Hall tensor is the $\epsilon$-rotation of the shear tensor.
The Hall term therefore carries exactly the same power of $c$ as the shear term, however the background quantities are scaled.
The limit leaves the ratio $\tilde\eta/\eta$ untouched, and whenever the Carrollian shear viscosity stays finite, so does the Hall viscosity.
With our orientation conventions $\eta_H=-\tilde\eta\,c^{\pm1}$ when $\eta_C=\eta\,c^{\pm1}$.
(We normalize $\epsilon^{\mu\nu\rho}$ in \eqref{eq:jensen} such that $\epsilon^{t12}>0$. Since \cite{Jensen2012} do not fix this sign explicitly, it has to be matched before the sign of $\tilde\eta$ is compared.)
The vorticity term survives if $\tilde\chi_\Omega$ grows as $1/c$, in which case we write $\chi_\varpi\equiv c\,\tilde\chi_\Omega$.
In the Landau frame of an uncharged fluid it is the pressure image of a vorticity-dependent energy density, since $\tilde\chi_\Omega$ is proportional to $\partial P/\partial\calE$ times a combination of equilibrium response functions \cite{Jensen2012}.

A word on normalization is in order.
Because we use $u_\mu u^\mu=-1$ in coordinates with $g_{tt}=-c^2$, our $\eta$ equals $c$ times the conventional viscosity.
The latter was expanded in \cite[Eq.~(3.101)]{Ciambelli2018a} as $\eta_1+\eta^{\rm C}/c^2$, where we write $\eta_1$ to avoid a clash with the Hall coefficient $\tilde\eta$ of \eqref{eq:jensen}.
The two terms correspond to two scalings, with $\eta_C=\eta_1$ in scaling A and $\eta_C=\eta^{\rm C}$ in scaling B.
In general both are present and their effects add up, but since they act on different perturbations we treat them separately.

\paragraph{Scaling A: $\eta,\zeta,\tilde\eta\propto c$.}
With $\eta=c\,\eta_C$, $\zeta=c\,\zeta_C$ and $\tilde\eta=-c\,\eta_H$, the stress is finite and the Goldstone gradients drop out:
\begin{equation}
\label{eq:scalingA}
  T^{ij}=P\,a^{ij}-2\eta_C\,\sigma_K^{ij}-\zeta_C\,\theta\,\delta^{ij}
  +2\eta_H\,(\epsilon\sigma_K)^{ij}-\chi_\varpi\,\varpi\,\delta^{ij}+O(c^2).
\end{equation}
Apart from the vorticity pressure, this is the constitutive relation \eqref{eq:Pi_even}.
At linear order its parity-even part agrees with the thermal branch of \cite{ArmasHave2024}, once their viscosity tensor is taken to be isotropic, as it must be for a fluid at rest.
The Hall and vorticity terms are not part of their framework.

\paragraph{Scaling B: $\eta,\zeta,\tilde\eta\propto 1/c$.}
With $\eta=\eta_C/c$, $\zeta=\zeta_C/c$ and $\tilde\eta=-\eta_H/c$, the stress has two levels,
\begin{equation}
\label{eq:scalingB}
  T^{ij}=P\,a^{ij}+\frac{1}{c^2}\,\Pi^{ij}[\sigma_K,\theta]+\Pi^{ij}[\sigma_\beta,\partial\!\cdot\!\beta]
  -\chi_\varpi\,\varpi\,\delta^{ij}+O(c^2),
\end{equation}
where $\Pi^{ij}[s,\Theta]\equiv-2\eta_C\,s^{ij}-\zeta_C\,\Theta\,\delta^{ij}+2\eta_H(\epsilon s)^{ij}$.
This is the structure $-\Sigma^{ij}/c^2-\Xi^{ij}$ of \cite{Ciambelli2018a}, and the same three coefficients control both levels.
The Goldstone strain enters at order one and acts on the momentum $(\calE+P)\beta_i$.
The geometric strain enters at order $1/c^2$, where momentum conservation becomes the constraint $\partial_j\Pi^{ij}[\sigma_K,\theta]=0$ at linear order.
At this order the energy equation gives a scalar constraint as well \cite[Eq.~(3.82)]{Ciambelli2018a}, which here reads
\begin{equation}
\label{eq:Fconstraint}
  \mathcal{F}\equiv2\eta_C\,\sigma_{K\,ij}\,\sigma_K^{ij}+\zeta_C\,\theta^2=0.
\end{equation}
The Hall term does not appear in $\mathcal{F}$, just as it does not appear in the entropy production.
For $\eta_C,\zeta_C>0$ the constraint forces $\sigma_K=\theta=0$, so in scaling B the fluid cannot sustain a time-dependent spatial geometry of finite amplitude.
Linear response is not affected, because $\mathcal{F}$ is quadratic.

\medskip
In both scalings the entropy production of the parent theory is non-negative for $\eta,\zeta\geq0$, the Hall term does not contribute to it, and $\chi_\varpi$ is thermodynamic.
The Hall viscosity thus survives the limit in either case.
The two scalings differ in which perturbations it acts on.

%=============================================================
\section{Linear dynamics}
\label{sec:linear}
%=============================================================

In this section we linearize the conservation equations of the two limiting theories around a fluid at rest on flat space, with $\mathbf{k}$ along $x$ and $w\equiv\calE+P$.
In both scalings the energy equation reduces at leading order to $\omega\,c_V\,\delta T=0$ with $c_V=d\calE/dT$, so the energy density is frozen, as we anticipated in Section~\ref{sec:geometry}.
The difference lies in the momentum equations.

\subsection{Scaling A: a frozen spectrum}
\label{subsec:A}

On flat space the stress \eqref{eq:scalingA} contains only the pressure and the vorticity term, and the momentum equations are
\begin{equation}
  -i\omega\,w\,\beta_\parallel+ik\,s\,\delta T+\chi_\varpi\,k^2\beta_\perp=0,
  \qquad
  -i\omega\,w\,\beta_\perp=0 ,
\end{equation}
with $\beta_\parallel$ and $\beta_\perp$ the components along and across $\mathbf{k}$.
The determinant of the linear system is proportional to $\omega^3$, so all modes have $\omega=0$.
A temperature gradient makes the momentum grow linearly in time, and for $\chi_\varpi\neq0$ a gradient of the Goldstone vorticity does the same.
A static configuration is therefore an equilibrium only if the total pressure $P-\chi_\varpi\varpi$ is uniform.
For $\chi_\varpi=0$ this allows any static Goldstone configuration.
None of the viscosities enters the flat-space spectrum.

The same is true in the framework of \cite{ArmasHave2024} for any thermal fluid at rest.
There the dissipative tensors act on $X_{\kappa\lambda}=\Lie_u h_{\kappa\lambda}-\vec u_\kappa\Lie_u\hat\tau_\lambda-\vec u_\lambda\Lie_u\hat\tau_\kappa$, which in our sign convention reduces to $2K_{\kappa\lambda}$ at $\vec u=0$ and vanishes on a static background.
An isotropic shear term $\mathfrak t\,(h^{\mu\rho}h^{\nu\sigma}+h^{\mu\sigma}h^{\nu\rho}-h^{\mu\nu}h^{\rho\sigma})$ in their dissipative stress $\tfrac12\eta^{\mu\nu\rho\sigma}X_{\rho\sigma}$ \cite[Eq.~(36)]{ArmasHave2024} gives $2\mathfrak t\,\sigma^{\mu\nu}$, so $\mathfrak t=-\eta$, consistent with their condition $\mathfrak t\leq0$.
Armas and Have impose symmetry of $\eta^{\mu\nu\rho\sigma}$ under exchange of index pairs, and this excludes a Hall term.
Once time reversal is broken, the antisymmetric structure $\tfrac{\eta_H}2(\epsilon^{\mu\rho}h^{\nu\sigma}+\epsilon^{\nu\rho}h^{\mu\sigma} + \epsilon^{\mu\sigma}h^{\nu\rho}+\epsilon^{\nu\sigma}h^{\mu\rho})$ is allowed too.
It reproduces \eqref{eq:Pi_H} and leaves the spectrum as it is.
Armas and Have also found that at $\vec u=0$ the linearized equations have non-trivial solutions only when the equilibrium temperature vanishes, and that the resulting mode is unaffected by the first-order coefficients \cite[Eq.~(24)]{ArmasHave2024}.
At non-zero temperature this agrees with the frozen spectrum found here.

\subsection{Kubo formulas}
\label{subsec:kubo}

In scaling A the only way to measure the transport coefficients is through the response to a time-dependent geometry, for instance through the normal stresses of Section~\ref{subsec:normal} or through a Kubo formula.
A homogeneous perturbation $h_{xy}(t)$ gives $K_{xy}=\tfrac12\partial_th_{xy}$ and, from \eqref{eq:scalingA},
\begin{equation}
  \delta\langle T^{xy}\rangle = -P\,h_{xy}-\eta_C\,\partial_t h_{xy},\qquad
  \delta\langle T^{xx}\rangle = -\delta\langle T^{yy}\rangle = \eta_H\,\partial_t h_{xy},
\end{equation}
where the first term comes from $a^{xy}=-h_{xy}$ in the ideal stress.
We couple the source as $\int T^{xy}h_{xy}$, take the time dependence to be $e^{-i\omega t}$, and define $G^R$ as the full linear response,
\begin{equation}
  \delta\langle T^{ij}\rangle(\omega)=-G^R_{T^{ij}T^{xy}}(\omega)\,h_{xy}(\omega).
\end{equation}
This is the sum of the retarded commutator $-i\int dt\,d^2x\,e^{i\omega t}\,\Theta(t)\,\langle[T^{ij}(t,\mathbf{x}),T^{xy}(0,\mathbf{0})]\rangle$ and of contact terms, which come from the explicit dependence of the operator $T^{ij}$ on the source.
The minus sign is there because a source coupled as $+\int T^{xy}h_{xy}$ in the action enters the Hamiltonian with the opposite sign.
Then $G^R_{T^{xy}T^{xy}}=P-i\omega\,\eta_C+O(\omega^2)$, and
\begin{equation}
\label{eq:kubo}
  \eta_C = -\lim_{\omega\to0}\frac{1}{\omega}\,\mathrm{Im}\,G^R_{T^{xy}T^{xy}}(\omega,\mathbf{0}),
  \qquad
  \eta_H = \lim_{\omega\to0}\frac{1}{\omega}\,\mathrm{Im}\,G^R_{T^{xx}T^{xy}}(\omega,\mathbf{0}).
\end{equation}
These are the Carrollian versions of the Kubo formulas of \cite{SaremiSon2012,Jensen2012}.
Under the reflection $y\to-y$, $T^{xx}$ is even and $T^{xy}$ is odd.
The mixed response therefore vanishes in any reflection-invariant state, and the second formula isolates the Hall viscosity.
It is important not to drop the contact terms.
For the paramagnet of Section~\ref{subsec:spinexample} the operators $T^{xx}$ and $T^{xy}$ are proportional to $\partial_th_{ij}$ and vanish at $h_{ij}=0$, so the commutator is zero and all of $\eta_H$ comes from a contact term.

In scaling B the same formulas hold at linear order for the coefficient of the $1/c^2$ term in \eqref{eq:scalingB}.
Beyond linear order the constraint \eqref{eq:Fconstraint} excludes a sustained strain, so the normal stresses of Section~\ref{subsec:normal} can be observed only in scaling A.

\subsection{Scaling B: Goldstone diffusion and Hall rotation}
\label{subsec:B}

In scaling B the energy equation still freezes $\delta T$, and for $\omega\neq0$ we may set $\delta T=0$.
The momentum, on the other hand, now obeys
\begin{equation}
\label{eq:matrix}
  \begin{pmatrix}
    -i\,w\,\omega + (\eta_C+\zeta_C)k^2 & (\chi_\varpi-\eta_H)\,k^2\\[2pt]
    \eta_H\,k^2 & -i\,w\,\omega + \eta_C\,k^2
  \end{pmatrix}
  \begin{pmatrix} \beta_\parallel\\ \beta_\perp\end{pmatrix} = 0 .
\end{equation}
The shear viscosity damps both components at the same rate, because $2\partial_j\sigma^{ij}_\beta=\nabla^2\beta^i$ in two dimensions, while the bulk viscosity acts on $\beta_\parallel$ only.
The Hall viscosity couples the two components, and the vorticity term feeds the curl of $\beta$ into the longitudinal force.
The frequencies are
\begin{equation}
\label{eq:modes}
  \omega_\pm = -\,\frac{i\,k^2}{w}\left[\eta_C+\frac{\zeta_C}{2}
  \mp\sqrt{\frac{\zeta_C^2}{4}+\eta_H\chi_\varpi-\eta_H^2}\,\right].
\end{equation}
Neither mode grows exponentially if and only if
\begin{equation}
\label{eq:stability}
  \eta_C\left(\eta_C+\zeta_C\right)+\eta_H\left(\eta_H-\chi_\varpi\right)\geq0 ,
\end{equation}
provided that $\eta_C+\zeta_C/2\geq0$, which is guaranteed by the second-law conditions $\eta_C\geq0$ and $\zeta_C\geq0$.
For $\chi_\varpi=0$ the condition is automatically satisfied, and the only effect of the Hall viscosity is to give the modes a real part once $|\eta_H|>\zeta_C/2$.
For $\chi_\varpi\neq0$ it restricts the Hall viscosity in terms of the vorticity coefficient.
This restriction does not follow from the second law, since both coefficients are non-dissipative.
It is a stability requirement of the first-order theory, of the kind found for Carrollian fluids in \cite{Poovuttikul2020}.

The physics is easiest to see for a conformal fluid, where tracelessness of \eqref{eq:jensen} sets $\zeta_C=\chi_\varpi=0$ and
\begin{equation}
\label{eq:modes_conf}
  \omega = \frac{\pm\,\eta_H - i\,\eta_C}{w}\,k^2 ,
\end{equation}
with circularly polarized eigenvectors.
A momentum perturbation of wavenumber $k$ rotates at angular frequency $|\eta_H|k^2/w$, in a sense fixed by the sign of $\eta_H$, and at the same time decays at the rate $\eta_Ck^2/w$.
The ratio of the two rates measures $\eta_H/\eta_C$.
That the Hall viscosity acts at this order is due to the absence of sound.
In the relativistic parent theory the longitudinal channel is a sound mode with $\omega\simeq\pm c_sk$.
A Hall coupling of order $k^2$ then moves the frequencies only at higher order in $k$, and its leading effect is a small transverse component of the sound wave \cite{NicolisSon2011}.
When $c_s\propto c$ goes to zero both channels become diffusive, and $\eta_H$ enters the spectrum at the same order as $\eta_C$.

\subsection{Supertranslations and the Ehresmann connection}
\label{subsec:super}

For scaling B there is a question of consistency that does not arise in scaling A.
Suppose that the energy flux vanishes exactly, $T^i{}_t=0$, as the Ward identity of local Carroll boosts demands.
On flat space the energy density is then constant in time at every point, so that $Q_f=\int d^2x\,f(\mathbf{x})\,\calE$ is conserved for every function $f$.
These charges generate the supertranslations $t\to t+f(\mathbf{x})$, of which the boosts are the linear ones \cite{Cotler2024,Bruce2026}.
Let us act with a supertranslation on a uniform stationary state.
The stress remains equal to $P\delta_{ij}$, while the momentum density is shifted by $w\,\partial_if$.
Since $Q_f$ commutes with the Hamiltonian, the new state is stationary as well.
In any system with $T^i{}_t=0$, momentum profiles of the form $\pi_i=w\,\partial_if$ are therefore exactly static, for every $f$ and at every wavelength.

The stress of scaling B is not compatible with this.
For $\beta_i=\partial_if$, equation \eqref{eq:scalingB} gives the force
\begin{equation}
\label{eq:super_force}
  -\partial_j\Pi^{ij}=(\eta_C+\zeta_C)\,\partial^i\nabla^2f-\eta_H\,\epsilon^{ij}\partial_j\nabla^2f ,
\end{equation}
while the vorticity pressure does not contribute.
The force vanishes for all $f$ only if $\eta_C+\zeta_C=0$ and $\eta_H=0$, and since $\eta_C,\zeta_C\geq0$ this means that all three viscosities vanish.
A fluid that couples to the Carroll structure $(v,h)$ alone, with energy and momentum as its only densities, thus has no viscous Goldstone dynamics.
Of the four coefficients only $\chi_\varpi$ survives.
This explains why the spectrum of the thermal branch is frozen.

The $c\to0$ limit gets around this conclusion because it does not describe a fluid of this kind.
The energy flux of the parent is $-c^2w\beta^i$, so that $Q_f$ is conserved only up to terms of order $c^2$, and the parent metric $-c^2(dt-b_idx^i)^2+a_{ij}dx^idx^j$ retains the Ehresmann connection $b_i$.
Under $t\to t+f$ the inverse velocity $\beta_i$ of \cite{Ciambelli2018a} is invariant, $b_i$ shifts by a gradient, and the momentum density is $w(\beta_i+b_i)$.
In scaling B, $\beta_i$ is measured relative to this connection, which we have set to zero.
A fixed connection breaks the supertranslations with $\partial_i\partial_jf\neq0$ but not the boosts, for which \eqref{eq:super_force} vanishes.
Strictly speaking, then, scaling B describes a fluid on a Carroll structure together with a fixed closed Ehresmann connection.
A system whose energy flux vanishes exactly can realize it only if it contains a field that supplies the connection.

\subsection{Causality of a relativistic parent}
\label{sec:mis}

One may also ask whether scaling B can be reached as the limit of a causal relativistic fluid.
First-order hydrodynamics in the Landau frame propagates signals at infinite speed \cite{HiscockLindblom1985,Pu2010}, and one way to cure this is to let the viscous stresses relax towards their first-order values \cite{IsraelStewart1979}.
For the Goldstone strain in scaling B this amounts to
\begin{equation}
\label{eq:mis}
  \tau_\pi\,\partial_t\pi^{ij} + \pi^{ij} = -2\eta_C\,\sigma_\beta^{ij}, \qquad
  \tau_\Pi\,\partial_t\Pi + \Pi = -\zeta_C\,\partial_k\beta^k ,
\end{equation}
where we leave aside $\eta_H$, which would need a relaxation time of its own.
In the transverse channel one obtains
\begin{equation}
  \tau_\pi\,\omega^2 + i\omega - D\,k^2 = 0,\qquad D=\frac{\eta_C}{w}.
\end{equation}
Both roots lie in the lower half-plane for every $\tau_\pi>0$, so stability alone does not bound the relaxation time.
At large $k$ the modes become fronts with speed $v_\perp=(\eta_C/w\tau_\pi)^{1/2}$.
In the longitudinal channel $v_\parallel^2=(\eta_C/\tau_\pi+\zeta_C/\tau_\Pi)/w$, without the contribution from the speed of sound that appears in the relativistic result \cite{HiscockLindblom1983,Pu2010}.

Now consider the parent theory, with $c$ explicit and $\eta$ normalized as in \eqref{eq:jensen}.
Its transverse front speed satisfies $v_f^2=c\,\eta/(w\,\tau_\pi)$, and causality, $v_f\leq c$, requires $\tau_\pi\geq\eta/(c\,w)$.
In scaling A, where $\eta=c\,\eta_C$, the bound is $\tau_\pi\geq\eta_C/w$ and stays finite as $c\to0$.
In scaling B, where $\eta=\eta_C/c$, it becomes $\tau_\pi\geq\eta_C/(c^2\,w)$.
The relaxation time must then grow at least as $1/c^2$, and the diffusive window $\omega\ll\tau_\pi^{-1}$ closes in the limit.
Within this type of completion we therefore do not expect to find the diffusion and Hall rotation of Section~\ref{subsec:B} in the strict limit of a causal relativistic fluid, although other completions might behave differently.

These considerations tell us what to look for if we want to realize scaling B with exact Carroll symmetry.
The connection has to be part of the system, and the microscopic relaxation time must not be inherited from a causal relativistic parent.
In the next section we present a model that satisfies both requirements.

%=============================================================
\section{A Carroll-invariant model of scaling B}
\label{sec:model}
%=============================================================

The spin-connection mechanism of Section~\ref{sec:spin} realizes scaling A only.
In this section we construct a system with exact Carroll symmetry that realizes the stress \eqref{eq:scalingB} of scaling B, at both levels and with $\eta_H\neq0$.
The idea is to combine a scalar field, which serves as a clock and supplies the connection, with an ordinary fluid that evolves in the time shown by this clock.
We first show that such a fluid obeys the equations of scaling B when its particles are heavy and its kinematic viscosities stay finite.
After that we give a microscopic example in which the Hall viscosity can be calculated.
Derivations and details of the simulations are deferred to Appendix~\ref{app:model}.

\subsection{Clock and matter}
\label{subsec:clock}

Let $\Phi(t,\mathbf{x})$ be a scalar field with $\dot\Phi>0$, whose value we regard as the reading of a local clock.
The matter is described by a rotation-invariant Lagrangian density $\mathcal{L}_m$ without explicit time dependence, for variables $\chi$ on a space with metric $h_{ij}$ and rate of strain $K_{ij}$, and we denote by $n$ the number density of its particles on the surfaces of constant $\Phi$, smoothed over a few interparticle distances.
Consider the action
\begin{equation}
\label{eq:clock_action}
  S=\int dt\,d^2x\sqrt h\left[\left(\calE_0+\calE_1n\right)\dot\Phi^2+\dot\Phi\,\mathcal{L}_m\!\left(\chi,\frac{\dot\chi}{\dot\Phi},D_i\chi;h_{ij},\frac{K_{ij}}{\dot\Phi}\right)\right],
\end{equation}
where $\calE_0>0$ and $\calE_1\geq0$ are constants, $D_i=\partial_i+b_i\,\partial_t$ and $b_i=-\partial_i\Phi/\dot\Phi$.
The second term equals $\int d\Phi\,d^2x\sqrt h\,\mathcal{L}_m$.
It describes matter that evolves in the time $\Phi$, and it does not change under any reparametrization of $t$, even if this depends on $\mathbf{x}$.
In the first term, $n$ is defined on the surfaces of constant $\Phi$ and does not depend on how these are labeled by $t$, and $\dot\Phi$ is unchanged by $t\to t+f(\mathbf{x})$.
The action couples only to the Carroll structure $(v,h)$.
On flat space it is exactly invariant under the Carroll group and under all supertranslations, whatever the matter Lagrangian may be.

Because the matter term is homogeneous of degree one in time derivatives, it does not contribute to the energy density.
For matter at rest the energy density and pressure are
\begin{equation}
\label{eq:clock_eos}
  \calE=\left(\calE_0+\calE_1n\right)\dot\Phi^2,\qquad P=\calE_0\,\dot\Phi^2+\dot\Phi\,P_m ,
\end{equation}
where $P_m$ is the pressure of the matter in its own time, and $T^i{}_t=0$ holds identically.
The Carrollian energy is non-negative and frozen at every point.
The particles carry a fraction $\calE_1n/(\calE_0+\calE_1n)$ of it, which can be anything between zero and one.

Clock and matter act on each other.
If we solve \eqref{eq:clock_eos} for $\dot\Phi$ at given $\calE$,
\begin{equation}
\label{eq:rate}
  \dot\Phi=\left(\frac{\calE}{\calE_0+\calE_1n}\right)^{1/2},
\end{equation}
we see that the clock runs more slowly where the particles are dense.
In the other direction, each particle contributes $\int d\Phi\,\calE_1\dot\Phi$ to the action and is therefore pushed by the force $\calE_1\partial_i\dot\Phi$.
To linear order around the uniform state with $\dot\Phi=1$ the momentum density is $w\,b_i+p_i$ with $w=\calE+P$, where $p_i$ is the momentum density of the matter.
In terms of $\beta_i\equiv p_i/w$ the equations of motion are
\begin{equation}
\label{eq:clock_lin}
  w\,\partial_tb_i=-w\,\partial_i\dot\Phi,\qquad
  w\,\partial_t\beta_i=\calE_1n\,\partial_i\dot\Phi-\partial_iP_m-\partial^j\Pi_{ij} ,
\end{equation}
where $\Pi_{ij}$ is the viscous stress of the matter.
Adding them we obtain the momentum equation of a Carrollian fluid with the pressure \eqref{eq:clock_eos},
\begin{equation}
\label{eq:clock_sum}
  \partial_t\left[w\,(b_i+\beta_i)\right]=-\partial_iP-\partial^j\Pi_{ij} .
\end{equation}

The field $b_i$ is the Ehresmann connection that was missing in Section~\ref{subsec:super}, and $D_i$ is the corresponding covariant derivative.
Boosts and supertranslations shift $b_i$ but leave the matter variables, as functions of $\Phi$ and $\mathbf{x}$, unchanged.
Accordingly $\beta_i$ is invariant, and it can be identified with the inverse velocity of \cite{Ciambelli2018a}.
In a uniform state $\Phi=t-f(\mathbf{x})$ with an arbitrary static $f$, and $w\,b_i=w\,\partial_if$ is precisely the static momentum profile that supertranslation invariance requires.

For $\calE_1=0$ the action is that of a parametrized field theory \cite{IshamKuchar1985} supplemented by the kinetic term of an electric scalar.
The propagating Carroll fields of \cite{Ecker2024} are based on a similar mechanism, in which one scalar grows linearly in time in the background and the other then obeys a wave equation.

\subsection{Heavy matter and scaling B}
\label{subsec:heavy}

Let the matter be a non-relativistic fluid of particles of mass $m$.
Its mass density $nm$ plays the role that the inertial mass density $w/c^2$ plays in a relativistic fluid, and this suggests the definition
\begin{equation}
\label{eq:cstar}
  c_*^2\equiv\frac{w}{nm} .
\end{equation}
The velocity of the matter in clock time is then $u^i=p^i/(nm)=c_*^2\beta^i$, in analogy with $v^i=c^2\beta^i$ in the relativistic parent.
In a time-dependent metric the viscous stress of such a fluid depends on the sum of the strain rate of the geometry and the gradient of the velocity.
Denoting its shear, bulk and Hall viscosities by $\eta_C/c_*^2$, $\zeta_C/c_*^2$ and $\eta_H/c_*^2$, we can write the full stress as
\begin{equation}
\label{eq:model_stress}
  T^{ij}=P\,h^{ij}+\frac{1}{c_*^2}\,\Pi^{ij}[\sigma_K,\theta]+\Pi^{ij}[\sigma_\beta,\partial\!\cdot\!\beta] ,
\end{equation}
which is the stress \eqref{eq:scalingB} of scaling B with $c_*$ in place of $c$.
Note that $c_*$ is a property of the matter and has nothing to do with a limiting speed.
(For the Hall term, the equality of the two levels involves the internal angular momentum of the particles. We return to this point in Section~\ref{subsec:pairvisc}.)

The combinations $\eta_C/w$ and $\eta_H/w$ are the kinematic viscosities of the matter.
Scaling B is reached when these stay finite while the particles become heavy, $c_*\to0$.
In this limit the matter hardly moves, because particle conservation reads
\begin{equation}
  \partial_tn=-n\,c_*^2\,\partial_k\beta^k ,
\end{equation}
and $n$ no longer responds to $\beta_i$.
Neither do the energy density of the matter, $P_m$ and $\dot\Phi$.
The spectrum then consists of the two modes \eqref{eq:modes} of $\beta_i$ and of modes of these scalar quantities, which evolve independently of $\beta_i$.

When $c_*$ is small but finite, the longitudinal momentum couples to a sound wave of speed $c_s$, with
\begin{equation}
\label{eq:model_sound}
  c_s^2=\frac1m\left[\frac{\partial P_m}{\partial n}+\frac{\calE_1^2\,n}{2(\calE_0+\calE_1n)}\right]=O(c_*^2),
\end{equation}
where the second term is the restoring force exerted by the clock.
Sound can be neglected at wavenumbers $k\gg c_sw/\max(\eta_C,|\eta_H|)$, a range that extends to all $k$ as $c_*\to0$.
Scaling B emerges from its relativistic parent in the same way (Section~\ref{subsec:B}), but the two obstructions of Section~\ref{sec:linear} are now absent.
The connection is dynamical, and the microscopic relaxation time of the matter can stay finite, since its dynamics in clock time involves no limiting speed.

The energy equation also has the structure found in Section~\ref{sec:limit}.
A strain of the geometry does work at the rate $-T^{ij}K_{ij}$ per unit area, and for $\beta_i=0$ this gives
\begin{equation}
\label{eq:model_heat}
  \partial_t\calE+(\calE+P)\,\theta=\frac{1}{c_*^2}\,\mathcal{F},
\end{equation}
with $\mathcal{F}$ defined in \eqref{eq:Fconstraint}.
At finite $c_*$ this is ordinary viscous heating, and in the limit $c_*\to0$ it turns into the constraint $\mathcal{F}=0$.
Momentum conservation at order $1/c_*^2$ likewise gives $\partial_j\Pi^{ij}[\sigma_K,\theta]=0$, and the Kubo formulas \eqref{eq:kubo} hold for the $1/c_*^2$ term.

\subsection{A microscopic chiral fluid}
\label{subsec:micro}

We still need an example of matter whose kinematic viscosities, including the Hall viscosity, stay finite as $m\to\infty$.
Hall viscosities are known to arise in fluids of spinning particles \cite{MarkovichLubensky2021,Han2021}, from chiral collisions \cite{Fruchart2022}, and in particle-based simulation methods \cite{JiaoYang}; a review is given in \cite{FruchartReview2023}.
For our purposes it is convenient to use two pair forces that are linear in the relative velocity $\mathbf{v}_{ab}$ of two particles at distance $r$,
\begin{equation}
\label{eq:pair_force}
  F^i_{ab}=-m\gamma\,\mathsf{h}(r)\,\hat r^i\,(\hat{\mathbf{r}}\!\cdot\!\mathbf{v}_{ab})+m\Omega\,\mathsf{h}(r)\,\epsilon^{ij}v_{ab}^j ,
\end{equation}
where $\mathsf{h}\geq0$ is a smooth function that vanishes beyond a range $a$.
Both forces are taken proportional to the mass, so that the viscosities $\eta_C/c_*^2$ and $\eta_H/c_*^2$ grow in the way that scaling B requires.
The first force is a friction along the line of centers.
The second is gyroscopic.
Like a magnetic force it acts at right angles to the relative velocity and does no work, and it turns the relative velocity in a sense given by the sign of $\Omega$.
It is this force that breaks parity and time reversal.

Both forces can be derived from a Lagrangian that is local, rotation invariant and free of explicit time dependence,
\begin{equation}
\label{eq:micro_L}
  L_m=\sum_a\tfrac12m\,\mathbf{v}_a^2-\tfrac12m\Omega\sum_{a<b}G(r_{ab})\,\dot\theta_{ab}+L_{\rm bath},\qquad G(r)=\int_r^{a}2\,\mathsf{h}(r')\,r'\,dr' ,
\end{equation}
where $\theta_{ab}$ is the polar angle of $\mathbf{x}_a-\mathbf{x}_b$.
The second term gives the gyroscopic force.
In $L_{\rm bath}$ the distance $r_{ab}$ of each pair within range is coupled to a set of harmonic oscillators, which represent internal degrees of freedom of the pair and produce the friction in the standard way \cite{CaldeiraLeggett1983}.
At temperature $\Theta$ the oscillators also exert a random force along $\hat{\mathbf{r}}$, whose strength is fixed by detailed balance.
Without the gyroscopic term the model reduces to dissipative particle dynamics \cite{Hoogerbrugge1992,EspanolWarren1995}, which is widely used to simulate simple fluids.
Momentum, angular momentum and energy are all conserved.

The equilibrium state of this fluid is an ordinary thermal state.
The gyroscopic force has no influence on it, for the same reason that a magnetic field has no influence on the thermodynamics of classical charges.
The particles are distributed uniformly and without any order, their velocities have a Maxwell distribution, and the pressure is that of an ideal gas, $P_m=n\Theta$.
One could add conservative pair forces, but as $c_*\to0$ these would affect the viscosities only through the distribution of the positions.

\subsection{Viscosities}
\label{subsec:pairvisc}

As $c_*\to0$ the particles do not move during the time in which their momenta relax.
The momenta then obey linear equations with coefficients that are random but fixed, and the fluctuations of these coefficients average out if the mean number of neighbors, $z=\pi a^2n$, is large.
For a momentum wave we find the equation of motion \eqref{eq:matrix} with (see Appendix~\ref{app:kinetic})
\begin{equation}
\label{eq:pair_eta}
  \eta_C=\tfrac14\,w\gamma D,\qquad \zeta_C=\tfrac12\,w\gamma D,\qquad \eta_H=w\,\Omega D,\qquad \chi_\varpi=0,\qquad
  D=\frac n4\int d^2r\,r^2\,\mathsf{h}(r)
\end{equation}
For $\mathsf{h}=(1-r^2/a^2)^2$, which we use below, $D=za^2/48$.
Since the friction and gyroscopic rates are independent, the ratio
\begin{equation}
\label{eq:ratio}
  \frac{\eta_H}{\eta_C}=\frac{4\,\Omega}{\gamma}
\end{equation}
can take any value of either sign.
At finite $z$ there are corrections to the coefficients of relative order $1/z$, but $\chi_\varpi$ vanishes exactly, as follows from the Onsager relations combined with a reflection.
The second-law conditions and the stability condition \eqref{eq:stability} are always satisfied.
The modes \eqref{eq:modes} acquire a real part when $|\eta_H|>\zeta_C/2=\eta_C$, that is for $|\Omega|>\gamma/4$, and for $\gamma\to0$ the momentum rotates without damping.

The response to a time-dependent metric is more subtle, and it brings us back to Section~\ref{sec:spin}.
The gyroscopic interaction carries internal angular momentum, with a density $-nm\,\Omega D$ that is quadratic in $n$.
Suppose that each particle carries in addition an intrinsic spin $S$, which couples to the geometry through $-S\omega_t$ as in \eqref{eq:WZ} and exerts no force on the fluid.
In the response to a homogeneous strain the gyroscopic term drops out, and applying \eqref{eq:etaH_spin} to the spins gives a Hall viscosity $\tfrac12nS$.
This equals the Hall viscosity $\eta_H/c_*^2=nm\,\Omega D$ of the equation of motion if $S=2m\Omega D$.
For this value the total density of internal angular momentum is stationary with respect to $n$, and density perturbations do not carry a magnetization current that would add to the momentum $w\beta_i$.
Both levels of the stress \eqref{eq:model_stress} then have the coefficients \eqref{eq:pair_eta}.
For any other value of $S$ the equation of motion of $\beta_i$ is the same, and the difference in the stress is compensated by a magnetization current, in line with the discussion in Section~\ref{subsec:qh}.
The details are given in Appendix~\ref{app:metric}.

\subsection{Numerical test}
\label{subsec:numerics}

We have tested these results numerically in two steps.

\begin{figure}[!t]
\centering
\includegraphics[width=\textwidth]{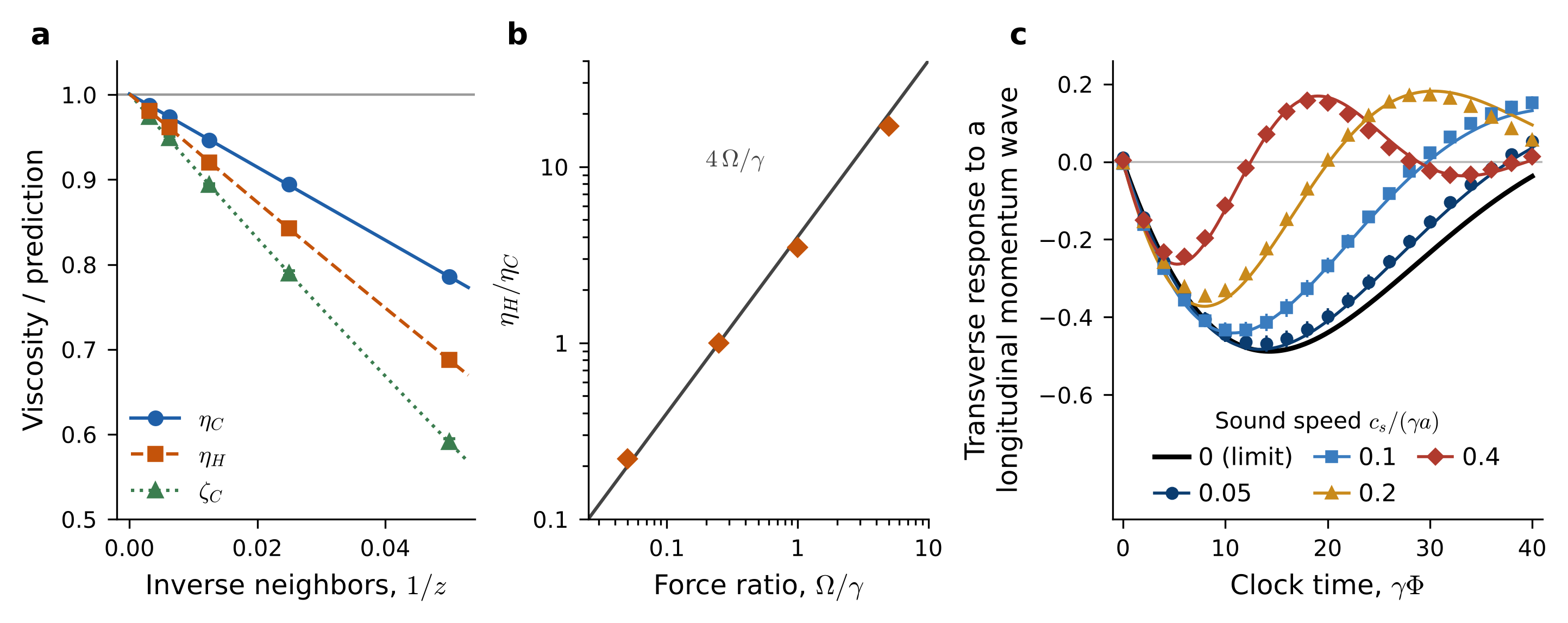}
\caption{The heavy chiral fluid. (a) Viscosities in the limit $c_*\to0$, divided by the prediction \eqref{eq:pair_eta} for many neighbors, against the inverse mean number of neighbors $z$, for $\Omega=\gamma$. Lines are quadratic fits in $1/z$. (b) Ratio of Hall to shear viscosity at $z=20$ (symbols) and the prediction \eqref{eq:ratio} for large $z$ (line, not a fit). (c) Molecular dynamics at finite mass, $z=20$ and $\Omega=\gamma$: normalized correlator of the transverse momentum at clock time $\Phi$ with the longitudinal momentum at $\Phi=0$, for $k=2\pi/(12a)$. Colored lines are linear hydrodynamics with the sound speed $c_s$ and fitted viscosities. The black line is the limit $c_*\to0$, computed independently and without fitted parameters. Error bars are jackknife errors over configurations in (a) and (b) and standard errors over 16 runs in (c).}
\label{fig:fluid}
\end{figure}

First we took the limit $c_*\to0$, where the positions are random and fixed, and solved the linear equations for the momenta.
The viscosities can be extracted either from the decay and rotation of a momentum wave or from the mean momentum flux in a uniform velocity gradient.
In both cases one measures the coefficients in the equation of motion of $\beta_i$.
(For the friction a velocity gradient is equivalent to a strain of the metric. The Hall response to the metric involves the spins, and we have obtained it only analytically, in Appendix~\ref{app:metric}.)
The results of the second method are shown in Figure~\ref{fig:fluid}(a).
The finite-$z$ corrections are of order $1/z$, and extrapolating from $z=20$ to $320$ we find $1.0009\pm0.0009$, $1.0014\pm0.0013$ and $1.0010\pm0.0008$ for $\eta_C$, $\zeta_C$ and $\eta_H$ relative to \eqref{eq:pair_eta}.
The coefficient $\chi_\varpi$ is zero within errors at every $z$.
The momentum wave gives the same viscosities up to a difference that decreases with $k$ (Appendix~\ref{app:sim}).
Figure~\ref{fig:fluid}(b) shows $\eta_H/\eta_C$ at $z=20$.
It follows \eqref{eq:ratio} from $0.22$ to $17$, with finite-$z$ corrections of at most $15\%$.

We then simulated the fluid at finite mass, using molecular dynamics in thermal equilibrium.
Figure~\ref{fig:fluid}(c) shows how a longitudinal momentum wave turns into a transverse one, for several values of the speed of sound $c_s=(\Theta/m)^{1/2}$.
Linear hydrodynamics with this speed of sound and three fitted viscosities describes the correlators, normalized to one at $\Phi=0$, with a root mean square deviation of at most $0.03$.
As $c_s$ decreases they approach the heavy-particle limit, in which there is no adjustable parameter.
At the larger values of $c_s$ the fitted viscosities exceed those of the limit at the same $z$.
For $\eta_H$ the excess is $29\%$, $30\%$, $14\%$ and $5\%$ at $c_s/(\gamma a)=0.4$, $0.2$, $0.1$ and $0.05$, with errors of $2$ to $4\%$.
We attribute this to the motion of the particles, which averages over their positions.

\subsection{Scope}
\label{subsec:scope}

The model shows that scaling B, with both levels of its stress and with an arbitrary ratio $\eta_H/\eta_C$, is compatible with exact Carroll symmetry and with a local action that has no explicit time dependence.
The matter can be a disordered fluid in thermal equilibrium that carries a finite fraction of the Carrollian energy and acts back on the clock.
The model is not meant to describe a specific material, and both the clock field and the pair forces \eqref{eq:pair_force} were chosen for simplicity.

Its range of validity is limited in two respects.
At finite $c_*$ sound returns at long wavelengths, $k\lesssim c_sw/\max(\eta_C,|\eta_H|)$, as it does in the relativistic parent, so that scaling B holds at all wavelengths only in the limit $c_*\to0$.
In addition, the two levels of the Hall stress agree in the metric formulation only for the particular intrinsic spin given above, although the dynamics of $\beta_i$ does not depend on it.
We also stress that the thermal state is one of the matter energy, which generates evolution in clock time.
A thermal state of the Carrollian energy itself is not normalizable in any Carroll-invariant system (Appendix~\ref{app:state}).

%=============================================================
\section{Horizons and conformal fluids}
\label{sec:holo}
%=============================================================

The examples of Section~\ref{sec:spin} are built from independent sites.
Strongly coupled Carrollian fluids with a Hall viscosity can be found on black hole horizons, and it is natural to ask whether conformal fluids provide further examples when they are taken to the Carroll limit.
The horizon results quoted below are taken from the literature.
What we add is their reading as Carrollian Hall viscosities in scaling A, and the conversion of the sign conventions of \cite{SaremiSon2012} to ours.

\subsection{Horizon membrane fluids}
\label{subsec:membrane}

The best-studied Carrollian fluid with known transport coefficients is the membrane fluid of a black hole or Rindler horizon.
Since its viscous stress is a finite response to the shear and expansion of the null generators, it belongs to scaling A.
For Einstein gravity in four dimensions, with $c=1$ and quantities per unit horizon area \cite{Damour1978,PriceThorne1986,ParikhWilczek1998},
\begin{equation}
  \eta = \frac{1}{16\pi G},\qquad \zeta = -\frac{1}{16\pi G},\qquad s = \frac{1}{4G}.
\end{equation}
The ratio $\eta/s=1/(4\pi)$ is the value of Kovtun, Son and Starinets \cite{KSS2003,KSS2005}, and Iqbal and Liu showed that it is fixed by horizon data \cite{IqbalLiu2009}.
It is not a universal bound, since higher-curvature corrections can lower it \cite{Brigante2008}.
The bulk viscosity is negative and violates \eqref{eq:positivity}.
This is related to the teleological character of the horizon, whose membrane equations must be solved with final rather than initial conditions \cite{PriceThorne1986}.
The positivity conditions of Section~\ref{sec:first} assume ordinary causal boundary conditions, which hold in the shear sector of the horizon but not in the bulk sector.

In Einstein gravity $\eta_H=0$ by parity, but there are two parity-odd extensions of interest.
A constant gravitational $\theta$-term is a total derivative.
It leaves the bulk field equations unchanged and affects horizon transport only at third order in derivatives \cite{FischlerKundu2016}.
A dynamical coupling, on the other hand, does produce a Hall viscosity.
Saremi and Son consider AdS$_4$ gravity with a scalar $\vartheta$ coupled through the term $-(\lambda/4)\,\vartheta\,{}^*\!RR$ in the Lagrangian density, on the black-brane background $ds^2=2H(r)\,dv\,dr-r^2f(r)\,dv^2+r^2d\mathbf{x}^2$ with horizon at $r=r_H$, and find \cite[Eq.~(32)]{SaremiSon2012}
\begin{equation}
\label{eq:saremi_son}
  \eta_A=-\frac{\lambda}{8\pi G_4}\left.\frac{r^4f'(r)\,\vartheta'(r)}{4H^2(r)}\right|_{r=r_H}.
\end{equation}
To translate this into our conventions, note that their Hall viscosity is defined by $T^{xy}\supset+\tfrac12\eta_A\,\partial_t(h_{xx}-h_{yy})$, whereas our \eqref{eq:Pi_H} gives $T^{xy}\supset-\tfrac12\eta_H\,\partial_t(h_{xx}-h_{yy})$.
Their orientation, $\epsilon^{vxy}=1$ with $v$ the ingoing time coordinate, induces $\epsilon^{xy}=+1$ on the spatial sections, as in our case, and the shear terms $-\eta\,\partial_th_{xy}$ agree.
The two definitions therefore differ only by a sign, $\eta_H=-\eta_A$.
Using their temperature $T=r_H^2f'(r_H)/(4\pi H(r_H))$ and entropy density $s=r_H^2/(4G_4)$, we can write the result in the compact form
\begin{equation}
\label{eq:etaH_s_holo}
  \frac{\eta_H}{s}=\frac{\lambda\,T\,\vartheta'(r_H)}{2H(r_H)} ,
\end{equation}
to be compared with $\eta/s=1/(4\pi)$.
It is determined entirely by the near-horizon geometry, and Saremi and Son already remarked that \eqref{eq:saremi_son} looks like a membrane-paradigm formula.
In our language, the Carrollian fluid on the horizon has a Hall viscosity set by the radial gradient of $\vartheta$ there.

For asymptotically flat black holes in Chern--Simons-modified gravity \cite{JackiwPi2003}, Zhao and Wang found the same structure directly in the membrane stress tensor \cite{ZhaoWang2016}.
The coefficient of their Hall-viscosity term depends on the Chern--Simons scalar near the horizon and is not fixed in sign, while $\eta$ and $\zeta$ keep their Einstein values.
If one reads the horizon fluid as a Carrollian fluid, as the membrane paradigm suggests, these horizons are strongly coupled examples of a Carrollian Hall viscosity in scaling A.
The mechanism is not the one of Section~\ref{sec:spin}, because parity is broken by the bulk coupling rather than by a spin density.
On such horizons $\eta_H$ would show up in the normal stresses of Section~\ref{subsec:normal} and in the Kubo formula \eqref{eq:kubo}.

\subsection{Conformal fluids in the Carroll limit}
\label{subsec:cft}

One might hope to obtain more examples by taking the Carroll limit of a relativistic conformal fluid with known $\eta$ and $\tilde\eta$, such as the holographic models of \cite{SaremiSon2012}.
Unfortunately, dimensional analysis shows that this does not work directly.
In a 2+1-dimensional conformal field theory at temperature $T$, $s\propto k_B(k_BT/\hbar c)^2$ and $\calE\propto k_BT\,(k_BT/\hbar c)^2$, while the conventional viscosities are both proportional to $\hbar(k_BT/\hbar c)^2$.
Our $\eta$ and $\tilde\eta$, which are $c$ times the conventional ones, therefore scale as $k_B^2T^2/(\hbar c)$.
At fixed $T$ this is scaling B, but then $\calE$ and $P$ diverge as $c^{-2}$.
For scaling A one needs $T\propto c$, and then $\calE$ and $P$ vanish as $c$.
A single conformal field theory thus has no Carroll limit in which both the transport coefficients and the thermodynamics stay finite.
Only the ratio $\eta_H/\eta_C=-\tilde\eta/\eta$ is inherited from the parent theory, since both coefficients come with the same power of $c$.
For Carrollian transport the horizon therefore seems to be a more natural holographic setting than the boundary of AdS.

%=============================================================
\section{Conclusions}
\label{sec:conclusions}
%=============================================================

In this paper we have studied the Hall viscosity of Carrollian fluids in 2+1 dimensions, both its microscopic origin and its effect on the dynamics.

For electric Carrollian theories the origin is easily stated.
Spinless fields see the spatial metric only through the volume form, and they have neither shear nor Hall viscosity.
Fields with spin couple to the temporal spin connection, which is boost invariant, and a state with spin density $\rho$ has $\eta_H=\rho/2$ and $\eta=0$.
We illustrated this with a paramagnet of localized spins and with the massive electric Carroll fermion.
The value of $\eta_H$ is the same as in quantum Hall fluids, but the shear viscosity vanishes because of ultra-locality and not because of a gap.
On horizons in gravity with a dynamical $\theta$-term the Hall viscosity has a different origin and is fixed by data at the horizon.

As for the dynamics, much depends on how the viscosities scale in the $c\to0$ limit.
Scaling A covers the thermal branch of \cite{ArmasHave2024}, horizon membranes and the spin-connection examples.
Its flat-space spectrum is frozen, and one has to look at the normal-stress difference $2\eta_H\dot\gamma$ of a sheared geometry, or at a mixed Kubo formula, in order to see $\eta_H$.
In scaling B the viscosities act on the Goldstone momentum, and $\eta_H$ rotates its polarization at the same order in $k$ at which the shear viscosity damps it.
This is possible only because a Carrollian fluid has no sound.
Stability then imposes the bound \eqref{eq:stability} on $\eta_H$.

We also found that Carroll symmetry alone is not enough for scaling B.
Supertranslation invariance makes every momentum profile $w\,\partial_if$ static, which excludes viscous Goldstone dynamics unless the fluid carries an Ehresmann connection, and causality indicates that scaling B is not the strict limit of a causal relativistic fluid.
The model of Section~\ref{sec:model} shows that these obstructions can nevertheless be overcome in a theory with exact Carroll symmetry.
There a clock field supplies the connection and shares the Carrollian energy with the particles of an ordinary fluid, which in turn act back on the clock.
Scaling B emerges when these particles are heavy.
With gyroscopic pair forces the coefficients can be calculated at both levels of the stress, and $\eta_H/\eta_C$ can take any value.

Many questions remain.
In our model the clock is introduced by hand and the pair forces are chosen for simplicity, and it would be interesting to find realizations in which this is not necessary.
Interacting Carroll field theories in which signals propagate at non-zero speed \cite{Ecker2024} seem promising.
With three scalars in 2+1 dimensions, for example, the combination $\epsilon^{ij}A^{12}_iA^{13}_j$ with $A^{ab}_i=\dot\phi^a\partial_i\phi^b-\dot\phi^b\partial_i\phi^a$ is Carroll invariant and odd under reflections, but we have not computed the transport coefficients to which it would lead.
One could also look at Carrollian theories with parity-odd couplings, such as the axion electrodynamics of \cite{RathiShukla2026}, or at partially filled Landau levels.
Carroll symmetry has been argued to emerge in flat bands \cite{Bagchi2023magic}, but in a band with Berry curvature the Carroll boosts no longer commute \cite{Iso2026}, and we do not know whether the Hall viscosity of a Landau level can be understood as a Carrollian spin-connection response.

On the hydrodynamic side, we have only linearized around a fluid at rest.
The moving branch of \cite{ArmasHave2024}, on which rotations are broken, admits several parity-odd structures that we have not analyzed.
A complete list of parity-odd hydrostatic terms, second-order parity-odd transport and the frame dependence of \eqref{eq:stability} would also be worth working out.
Finally, at null infinity of four-dimensional flat spacetime the boundary Carroll structure is three dimensional, and the bulk data can be described by a Carrollian fluid \cite{Ciambelli2018b} or by a sourced conformal Carrollian field theory \cite{Donnay2022}.
It would be interesting to see whether parity-odd radiative data admit a Hall-type description, and how this would be related to parity-odd memory observables such as the spin memory \cite{PSZ2016}.

\section*{Acknowledgments}

The author thanks the Center for Quantum Spacetime at Sogang University for providing research facilities. We used Claude Opus to assist with the numerical computations and the analysis of the results. The author takes full responsibility for the content of this paper.

%=============================================================
\appendix
\section{Kinematics of the \texorpdfstring{$c\to0$}{c->0} limit}
\label{app:limit}
%=============================================================

In this appendix we collect the steps that lead to \eqref{eq:limit_kin}.
We work to linear order in $h_{ij}$ and $\beta_i$ on the background $ds^2=-c^2dt^2+a_{ij}\,dx^idx^j$ with $a_{ij}=\delta_{ij}+h_{ij}$, and write $K_{ij}=\tfrac12\partial_th_{ij}$ and $\theta=\delta^{ij}K_{ij}$.
The Christoffel symbols with a time index are
\begin{equation}
  \Gamma^t_{ij}=\frac{1}{c^2}\,K_{ij},\qquad \Gamma^i_{tj}=K^i{}_j ,
\end{equation}
and $\Gamma^t_{tt}=\Gamma^t_{ti}=\Gamma^i_{tt}=0$.
With $v^i=c^2\beta^i$, the normalization $u_\mu u^\mu=-1$ gives
\begin{equation}
  u^t=\frac1c\,\gamma_\beta,\qquad u^i=c\,\beta^i\gamma_\beta,\qquad u_t=-c\,\gamma_\beta,\qquad u_i=c\,\beta_i\gamma_\beta,\qquad
  \gamma_\beta=(1-c^2\beta^2)^{-1/2},
\end{equation}
where $\beta^2=a_{ij}\beta^i\beta^j$.
The corrections in $\gamma_\beta$ are of relative order $c^2$, so at leading order in $c$ they drop out for any $\beta_i$.
The Goldstone gradients in \eqref{eq:limit_kin} are of the same relative order, however, and at that level the corrections are absent only because they are quadratic in $\beta_i$.
We therefore set $\gamma_\beta=1$ in what follows.

\paragraph{Gradient.}
The spatial components are
\begin{equation}
  \nabla_iu_j=\partial_iu_j-\Gamma^t_{ij}u_t-\Gamma^k_{ij}u_k
  =\frac1c\,K_{ij}+c\,\partial_i\beta_j ,
\end{equation}
where the term of order $1/c$ comes entirely from $\Gamma^t_{ij}$, and $\Gamma^k_{ij}u_k$ is quadratic.
The mixed components $\nabla_tu_j=c\,\partial_t\beta_j$ and $\nabla_ju_t$ are of first order or higher, but they enter the spatial projections only multiplied by $\Delta^{it}=\beta^i\gamma_\beta^2$ or $\Delta^{tt}=\beta^2\gamma_\beta^2$.
These factors do not vanish as $c\to0$, but the products are quadratic and drop out at linear order.
The difference $\Delta^{ij}-a^{ij}=u^iu^j$ is quadratic in $\beta_i$ as well.

\paragraph{Expansion and shear.}
With $\sqrt{-g}=c\sqrt a$,
\begin{equation}
  \nabla\!\cdot u=\frac{1}{\sqrt{-g}}\,\partial_\mu\big(\sqrt{-g}\,u^\mu\big)
  =\frac1c\,\partial_t\ln\sqrt a+c\,\partial_k\beta^k
  =\frac1c\left(\theta+c^2\,\partial_k\beta^k\right),
\end{equation}
and therefore
\begin{equation}
  \sigma^{ij}=2\nabla^{(i}u^{j)}-\delta^{ij}\,\nabla\!\cdot u
  =\frac2c\left(\sigma^{ij}_K+c^2\,\sigma^{ij}_\beta\right).
\end{equation}

\paragraph{Vorticity and Hall tensor.}
We take $\epsilon^{\mu\nu\rho}=\varepsilon^{\mu\nu\rho}/\sqrt{-g}$ with $\varepsilon^{t12}=+1$, so that $\epsilon^{tij}=\epsilon^{ij}/c$ with the spatial $\epsilon^{ij}$ of Section~\ref{sec:intro}.
In $\Omega$ only the term with $\mu=t$ is linear, because the others contain $u_i$ multiplied by a mixed component of $\nabla u$.
Hence
\begin{equation}
  \Omega=-\epsilon^{tij}u_t\nabla_iu_j
  =\epsilon^{ij}\Big(\frac1c\,K_{ij}+c\,\partial_i\beta_j\Big)=c\,\varpi ,
\end{equation}
since $K_{ij}$ is symmetric.
For $\tilde\sigma^{ij}$ we use $\epsilon^{itk}=-\epsilon^{tik}=-\epsilon^{ik}/c$ and $u_t=-c$.
The term with $\alpha=t$ then gives $\epsilon^{itk}u_t\,\sigma_k{}^j=\epsilon^{ik}\sigma_k{}^j$, while the terms with spatial $\alpha$ contain $u_k\,\sigma_t{}^j$ and are quadratic.
Thus $\tilde\sigma^{ij}=(\epsilon\sigma)^{ij}$.

\paragraph{Stress and momentum.}
Since $u^iu^j$ is quadratic, \eqref{eq:jensen} gives \eqref{eq:limit_stress} directly.
The mixed components are $T^t{}_i=(\calE+P)\,u^tu_i=(\calE+P)\,\beta_i$ and $T^i{}_t=(\calE+P)\,u^iu_t=-c^2(\calE+P)\,\beta^i$.
The viscous terms do not contribute to them at linear order, because $\sigma^{t}{}_i$ is quadratic.
We have checked these relations with computer algebra for general $h_{ij}(t,\mathbf x)$ and $\beta_i(t,\mathbf x)$.

%=============================================================
\section{Details of the Carroll-invariant model}
\label{app:model}
%=============================================================

\subsection{Coupling between clock and matter}
\label{app:clock}

The density in \eqref{eq:clock_action} is $n(\Phi,\mathbf{x})=\sum_a\delta_\ell(\mathbf{x}-\mathbf{x}_a(\Phi))$, where $\delta_\ell$ is a smooth, positive, isotropic and rapidly decaying function with unit integral.
The dynamics is most transparent if one uses $\Phi$ as the independent variable and $t(\Phi,\mathbf{x})$ as the field.
With $t'=\partial t/\partial\Phi=1/\dot\Phi$ the first term of \eqref{eq:clock_action} becomes $\int d\Phi\,d^2x\,(\calE_0+\calE_1n)/t'$ on flat space.
It contains $t'$ but not $t$ itself, so the conjugate quantity $\calE(\mathbf{x})=(\calE_0+\calE_1n)/t'^2$ is conserved at every point.
This is the frozen Carrollian energy.
Eliminating $t'$ leaves the effective Lagrangian (Routhian) $2\int d^2x\,[\calE\,(\calE_0+\calE_1n)]^{1/2}$ for the matter, which does not contain the velocities and exerts on particle $a$ the force
\begin{equation}
\label{eq:clock_force}
  \mathbf{F}_a=\calE_1\int d^2x\,\delta_\ell(\mathbf{x}-\mathbf{x}_a)\,\nabla\dot\Phi(\mathbf{x}) ,
\end{equation}
with $\dot\Phi$ given by \eqref{eq:rate}.
When the particles are at rest, the momentum balance of the clock can be verified pointwise and without linearization.
Let $w_0=(2\calE_0+\calE_1n)\dot\Phi^2$ be the part of $\calE+P$ that does not involve $P_m$.
Differentiating $w_0b_i=-(2\calE_0+\calE_1n)\dot\Phi\,\partial_i\Phi$ then gives
\begin{equation}
  \partial_t(w_0\,b_i)+n\,\calE_1\dot\Phi\,\partial_i\dot\Phi=-\partial_i\big(\calE_0\dot\Phi^2\big) ,
\end{equation}
where the second term on the left is the force density on the matter per unit $t$.

In equilibrium $\dot\Phi$ must be uniform, so that $\calE(\mathbf{x})=(\calE_0+\calE_1n(\mathbf{x}))\,\dot\Phi^2$ follows the particles.
The clocks at different points then run at the same rate, and equal clock time is equal time $t$.
As $c_*\to0$ the particles do not move, and the clocks remain synchronized while the momenta relax.
At finite $c_*$ a displacement of the particles changes $n$ at fixed $\calE$, and \eqref{eq:clock_force} provides the restoring force in \eqref{eq:model_sound}.

\subsection{Pair forces and viscosities}
\label{app:kinetic}

Varying the second term of \eqref{eq:micro_L} gives the force $-\tfrac12m\Omega\,r^{-1}G'(r)\,\epsilon^{ij}v_{ab}^j=m\Omega\,\mathsf{h}(r)\,\epsilon^{ij}v_{ab}^j$ on particle $a$ and the opposite force on $b$.
Although $\dot\theta_{ab}$ is singular when two particles coincide, the force is regular there.
For the friction we couple each pair to oscillators $q_\lambda$ through $-\tfrac12\sum_\lambda\mu_\lambda\omega_\lambda^2\,[q_\lambda-g_\lambda\,\psi(r_{ab})]^2$ with $\psi'(r)^2=\mathsf{h}(r)$.
Eliminating the oscillators with a constant (Ohmic) spectral function gives the friction in \eqref{eq:pair_force} and a random force $\sqrt{2m\gamma\Theta\,\mathsf{h}}\;\hat{\mathbf{r}}\,\xi_{ab}(t)$ with white noise $\xi_{ab}$, and no static force is left over.
Since only $r_{ab}$ enters, the friction conserves the angular momentum of the pair.

We now let $c_*\to0$ at fixed $w$, $n$, $\Theta$, $\gamma$ and $\Omega$.
The thermal velocity $(\Theta/m)^{1/2}$ is then of order $c_*$, and the positions can be taken as fixed.
For large $z$ a wave $\mathbf{v}_a=\mathbf{v}\,e^{i\mathbf{k}\cdot\mathbf{x}_a}$ obeys $\dot v^i=-\Lambda^{ij}v^j$ with
\begin{equation}
\label{eq:Lambda}
  \Lambda^{ij}=n\int d^2r\,\mathsf{h}(r)\left(\gamma\,\hat r^i\hat r^j-\Omega\,\epsilon^{ij}\right)\left(1-\cos\mathbf{k}\!\cdot\!\mathbf{r}\right) .
\end{equation}
We expand to order $k^2$ and use the angular averages $\tfrac38$, $\tfrac18$ and $\tfrac12$ of $\cos^4$, $\cos^2\sin^2$ and $\cos^2$.
This gives $\Lambda_{\parallel\parallel}=\tfrac34\gamma Dk^2$, $\Lambda_{\perp\perp}=\tfrac14\gamma Dk^2$ and $\Lambda_{\perp\parallel}=-\Lambda_{\parallel\perp}=\Omega Dk^2$, and comparison with \eqref{eq:matrix} yields \eqref{eq:pair_eta}.

At finite $z$ the matrix $\Lambda$ still obeys $\Lambda(\Omega)^{\sf T}=\Lambda(-\Omega)$, because the friction operator is symmetric and the gyroscopic operator antisymmetric.
A reflection changes the sign of $\Omega$ and of the off-diagonal elements.
Taken together, these two properties give $\Lambda_{\parallel\perp}=-\Lambda_{\perp\parallel}$, and hence $\chi_\varpi=0$, for every $z$.

\subsection{Internal angular momentum and response to the metric}
\label{app:metric}

In a time-dependent geometry the friction depends on the rate of change of the proper distance, $\hat{\mathbf{r}}\cdot\mathbf{v}_{ab}+K_{ij}\hat r^i\hat r^jr$, and therefore on $c_*^2\partial_i\beta_j+K_{ij}$.
This gives the parity-even part of both levels of \eqref{eq:model_stress}.

For the parity-odd part, $\dot\theta_{ab}$ in \eqref{eq:micro_L} has to be replaced by $\dot\theta_{ab}-\omega_t$, the rate of change of the angle relative to the local frame, and each spin contributes $-S\omega_t$.
The internal angular momentum per unit area is
\begin{equation}
  \rho(n)=nS-\frac{n^2}2\int d^2r\,\tfrac12m\Omega\,G(r)=nS-nm\,\Omega D(n) ,
\end{equation}
where $D\propto n$.
Consider particles at rest in a homogeneous strain.
Averaged over uniformly distributed positions, the pair term vanishes through second order in the strain and does not contribute to the stress at linear order.
The spins contribute as in Section~\ref{subsec:spinresponse}.
If we denote the coefficients in the metric formulation by a hat, this means that $\hat\eta_H=\tfrac12c_*^2nS$.

The momentum density that corresponds to the symmetric stress is $w\beta^i+\tfrac12\epsilon^{ij}\partial_j\rho$, as for the spin density in Section~\ref{subsec:qh}.
We require that its conservation, with $\partial_t\rho=-\rho'(n)\,n\,c_*^2\,\partial_k\beta^k$, reproduce the gyroscopic force $-w\Omega D\,\epsilon^{ij}\nabla^2\beta_j$.
This is the case if and only if
\begin{equation}
  \hat\eta_H=\tfrac12c_*^2\,nS,\qquad \hat\chi_\varpi=\hat\eta_H-w\Omega D .
\end{equation}
For every $S$ the equation of motion of $\beta_i$ is \eqref{eq:matrix} with \eqref{eq:pair_eta}.
For $S=2m\Omega D$ one has $\rho'(n)=0$, so the additional momentum density vanishes at linear order, and $\hat\eta_H=\eta_H$ and $\hat\chi_\varpi=0$.

The heating in \eqref{eq:model_heat} follows from Noether's identity.
The only explicit time dependence of the action is that of $h_{ij}$, so in a homogeneous state $\partial_t(\sqrt h\,\calE)=-\sqrt h\,T^{ij}K_{ij}$.

\subsection{Statistical state}
\label{app:state}

No Carroll-invariant system has a normalizable thermal state of the Carrollian energy.
To see this, note that the operator $e^{-H/\Theta}$ at temperature $\Theta$ commutes with the boosts, and that a boost with parameter $\boldsymbol\lambda$ shifts the total momentum by $\boldsymbol\lambda H$.
The momentum distribution in such a state would be invariant under arbitrary translations and could not be normalized.
The divergent partition functions found in \cite{deBoer2023,HuangMarsot2026} have the same origin.
An equilibrium state must therefore break the boosts.
Here this is done by the clock, which takes a definite configuration $\Phi=t-f(\mathbf{x})$, while the matter is in the thermal state of the Hamiltonian that generates evolution in $\Phi$.
This state is normalizable, because its Hamiltonian contains the kinetic energy of the matter momentum, and the matter momentum is invariant under boosts.

\subsection{Simulations}
\label{app:sim}

In all simulations $\mathsf{h}(r)=(1-r^2/a^2)^2$, and we use periodic square boxes of side $L$.
For $c_*\to0$ we draw $N=zL^2/(\pi a^2)$ uniformly random positions and solve the linear equations for the velocities.
To measure the viscosities from a momentum wave, we propagate a wave of wavenumber $k=2\pi/L$ to the times $0.5/\Lambda$ and $1.5/\Lambda$, where $\Lambda$ is the norm of \eqref{eq:Lambda}, and obtain the relaxation matrix from the projections onto the initial waves.
For a uniform velocity gradient we solve for the steady state, in which the disorder of the positions causes additional velocities of order the gradient times $a$, and measure the mean momentum flux.
This gives the viscosities at $k=0$.
The box sizes range from $L/a=8$ to $24$, and we average over $8$ to $60$ configurations.

For the wave, scattering by the disorder adds a contribution to $\eta_C$ that is approximately proportional to $k^2$.
At $z=20$ and $\Omega=\gamma$ it amounts to $12\%$ of the predicted $\eta_C$ at $L=12a$ and to $3\%$ at $L=24a$.
It grows with $\Omega/\gamma$ and corresponds to a damping of order $k^4$, which is the only damping that remains for $\gamma=0$.

The molecular dynamics simulations were done at $z=20$ and $L=12a$, with $16$ runs for each mass.
In each time step of $0.02/\gamma$ we integrate the forces of every pair exactly, by a rotation of the relative velocity followed by an Ornstein--Uhlenbeck step of its radial part.
This conserves momentum and leaves the thermal state exactly invariant.
We omit the force of the clock on the particles, which is of the same order in $c_*$ as the pressure; in other words, we set $\calE_1=0$.

%=============================================================


\begin{thebibliography}{99}

\bibitem{LevyLeblond1965}
J.-M.~L\'evy-Leblond,
``Une nouvelle limite non-relativiste du groupe de Poincar\'e,''
Ann.\ Inst.\ H.\ Poincar\'e A \textbf{3}, 1 (1965).

\bibitem{SenGupta1966}
N.~D.~Sen Gupta,
``On an analogue of the Galilei group,''
Nuovo Cim.\ A \textbf{44}, 512 (1966).

\bibitem{Duval2014a}
C.~Duval, G.~W.~Gibbons, P.~A.~Horvathy, and P.~M.~Zhang,
``Carroll versus Newton and Galilei: two dual non-Einsteinian concepts of time,''
Class.\ Quant.\ Grav.\ \textbf{31}, 085016 (2014),
\href{https://arxiv.org/abs/1402.0657}{arXiv:1402.0657}.

\bibitem{Duval2014c}
C.~Duval, G.~W.~Gibbons, and P.~A.~Horvathy,
``Conformal Carroll groups and BMS symmetry,''
Class.\ Quant.\ Grav.\ \textbf{31}, 092001 (2014),
\href{https://arxiv.org/abs/1402.5894}{arXiv:1402.5894}.

\bibitem{Hartong2015}
J.~Hartong,
``Gauging the Carroll Algebra and Ultra-Relativistic Gravity,''
JHEP \textbf{08}, 069 (2015),
\href{https://arxiv.org/abs/1505.05011}{arXiv:1505.05011}.

\bibitem{Ciambelli2019CS}
L.~Ciambelli, R.~G.~Leigh, C.~Marteau, and P.~M.~Petropoulos,
``Carroll Structures, Null Geometry and Conformal Isometries,''
Phys.\ Rev.\ D \textbf{100}, 046010 (2019),
\href{https://arxiv.org/abs/1905.02221}{arXiv:1905.02221}.

\bibitem{Ciambelli2018b}
L.~Ciambelli, C.~Marteau, A.~C.~Petkou, P.~M.~Petropoulos, and K.~Siampos,
``Flat holography and Carrollian fluids,''
JHEP \textbf{07}, 165 (2018),
\href{https://arxiv.org/abs/1802.06809}{arXiv:1802.06809}.

\bibitem{Donnay2022}
L.~Donnay, A.~Fiorucci, Y.~Herfray, and R.~Ruzziconi,
``Carrollian Perspective on Celestial Holography,''
Phys.\ Rev.\ Lett.\ \textbf{129}, 071602 (2022),
\href{https://arxiv.org/abs/2202.04702}{arXiv:2202.04702}.

\bibitem{Bagchi2022}
A.~Bagchi, S.~Banerjee, R.~Basu, and S.~Dutta,
``Scattering Amplitudes: Celestial and Carrollian,''
Phys.\ Rev.\ Lett.\ \textbf{128}, 241601 (2022),
\href{https://arxiv.org/abs/2202.08438}{arXiv:2202.08438}.

\bibitem{Bagchi2025review}
A.~Bagchi, A.~Banerjee, P.~Dhivakar, S.~Mondal, and A.~Shukla,
``The Carrollian Kaleidoscope,''
Eur.\ Phys.\ J.\ C \textbf{86}, 429 (2026),
\href{https://arxiv.org/abs/2506.16164}{arXiv:2506.16164}.

\bibitem{Ciambelli2018a}
L.~Ciambelli, C.~Marteau, A.~C.~Petkou, P.~M.~Petropoulos, and K.~Siampos,
``Covariant Galilean versus Carrollian hydrodynamics from relativistic fluids,''
Class.\ Quant.\ Grav.\ \textbf{35}, 165001 (2018),
\href{https://arxiv.org/abs/1802.05286}{arXiv:1802.05286}.

\bibitem{deBoer2018}
J.~de~Boer, J.~Hartong, N.~A.~Obers, W.~Sybesma, and S.~Vandoren,
``Perfect Fluids,''
SciPost Phys.\ \textbf{5}, 003 (2018),
\href{https://arxiv.org/abs/1710.04708}{arXiv:1710.04708}.

\bibitem{Kolekar2024}
K.~S.~Kolekar, T.~Mandal, A.~Shukla, and P.~Soni,
``Hydrodynamics in the Carrollian regime,''
Int.\ J.\ Mod.\ Phys.\ A \textbf{41}, 2650016 (2026), \href{https://doi.org/10.1142/S0217751X26500168}{doi:10.1142/S0217751X26500168},
\href{https://arxiv.org/abs/2409.18763}{arXiv:2409.18763}.

\bibitem{Damour1978}
T.~Damour,
``Black-hole eddy currents,''
Phys.\ Rev.\ D \textbf{18}, 3598 (1978).

\bibitem{PriceThorne1986}
R.~H.~Price and K.~S.~Thorne,
``Membrane viewpoint on black holes: Properties and evolution of the stretched horizon,''
Phys.\ Rev.\ D \textbf{33}, 915 (1986).

\bibitem{DonnayMarteau2019}
L.~Donnay and C.~Marteau,
``Carrollian Physics at the Black Hole Horizon,''
Class.\ Quant.\ Grav.\ \textbf{36}, 165002 (2019),
\href{https://arxiv.org/abs/1903.09654}{arXiv:1903.09654}.

\bibitem{FreidelJaiakson2023}
L.~Freidel and P.~Jai-akson,
``Carrollian hydrodynamics from symmetries,''
Class.\ Quant.\ Grav.\ \textbf{40}, 055009 (2023),
\href{https://arxiv.org/abs/2209.03328}{arXiv:2209.03328}.

\bibitem{RedondoYuste2023}
J.~Redondo-Yuste and L.~Lehner,
``Non-linear black hole dynamics and Carrollian fluids,''
JHEP \textbf{02}, 240 (2023),
\href{https://arxiv.org/abs/2212.06175}{arXiv:2212.06175}.

\bibitem{CiambelliLehner2023}
L.~Ciambelli and L.~Lehner,
``Fluid-gravity correspondence and causal first-order relativistic viscous hydrodynamics,''
Phys.\ Rev.\ D \textbf{108}, 126019 (2023),
\href{https://arxiv.org/abs/2310.15427}{arXiv:2310.15427}.

\bibitem{Poovuttikul2020}
N.~Poovuttikul and W.~Sybesma,
``First order non-Lorentzian fluids, entropy production and linear instabilities,''
Phys.\ Rev.\ D \textbf{102}, 065007 (2020),
\href{https://arxiv.org/abs/1911.00010}{arXiv:1911.00010}.

\bibitem{deBoer2020}
J.~de~Boer, J.~Hartong, E.~Have, N.~A.~Obers, and W.~Sybesma,
``Non-Boost Invariant Fluid Dynamics,''
SciPost Phys.\ \textbf{9}, 018 (2020),
\href{https://arxiv.org/abs/2004.10759}{arXiv:2004.10759}.

\bibitem{Novak2020}
I.~Novak, J.~Sonner, and B.~Withers,
``Hydrodynamics without boosts,''
JHEP \textbf{07}, 165 (2020),
\href{https://arxiv.org/abs/1911.02578}{arXiv:1911.02578}.

\bibitem{ArmasHave2024}
J.~Armas and E.~Have,
``Carrollian fluids and spontaneous breaking of boost symmetry,''
Phys.\ Rev.\ Lett.\ \textbf{132}, 161606 (2024),
\href{https://arxiv.org/abs/2308.10594}{arXiv:2308.10594}.

\bibitem{Have2026}
E.~Have,
``Fluids on null hypersurfaces and Carrollian hydrodynamics,''
\href{https://arxiv.org/abs/2610.30254}{arXiv:2610.30254}.

\bibitem{Bagchi2023}
A.~Bagchi, K.~S.~Kolekar, T.~Mandal, and A.~Shukla,
``Heavy-ion collisions, Gubser flow, and Carroll hydrodynamics,''
Phys.\ Rev.\ D \textbf{109}, 056004 (2024),
\href{https://arxiv.org/abs/2310.03167}{arXiv:2310.03167}.

\bibitem{Shukla2026}
A.~Shukla, R.~Singh, and P.~Soni,
``Carroll hydrodynamics with spin,''
Phys.\ Rev.\ D \textbf{114}, 065001 (2026), \href{https://doi.org/10.1103/mp5n-98rc}{doi:10.1103/mp5n-98rc},
\href{https://arxiv.org/abs/2601.15023}{arXiv:2601.15023}.

\bibitem{Chabirand2026}
V.~Chabirand, A.~Fiorucci, P.~M.~Petropoulos, and M.~Vilatte,
``Kinetic Theory of Carroll Hydrodynamics,''
\href{https://arxiv.org/abs/2605.06786}{arXiv:2605.06786}.

\bibitem{Avron1995}
J.~E.~Avron, R.~Seiler, and P.~G.~Zograf,
``Viscosity of Quantum Hall Fluids,''
Phys.\ Rev.\ Lett.\ \textbf{75}, 697 (1995),
\href{https://arxiv.org/abs/cond-mat/9502011}{arXiv:cond-mat/9502011}.

\bibitem{Avron1998}
J.~E.~Avron,
``Odd Viscosity,''
J.\ Stat.\ Phys.\ \textbf{92}, 543 (1998),
\href{https://arxiv.org/abs/physics/9712050}{arXiv:physics/9712050}.

\bibitem{Read2009}
N.~Read,
``Non-Abelian adiabatic statistics and Hall viscosity in quantum Hall states and
$p_x+ip_y$ paired superfluids,''
Phys.\ Rev.\ B \textbf{79}, 045308 (2009),
\href{https://arxiv.org/abs/0805.2507}{arXiv:0805.2507}.

\bibitem{ReadRezayi2011}
N.~Read and E.~H.~Rezayi,
``Hall viscosity, orbital spin, and geometry: paired superfluids and quantum Hall systems,''
Phys.\ Rev.\ B \textbf{84}, 085316 (2011),
\href{https://arxiv.org/abs/1008.0210}{arXiv:1008.0210}.

\bibitem{NicolisSon2011}
A.~Nicolis and D.~T.~Son,
``Hall viscosity from effective field theory,''
\href{https://arxiv.org/abs/1103.2137}{arXiv:1103.2137}.

\bibitem{Jensen2012}
K.~Jensen, M.~Kaminski, P.~Kovtun, R.~Meyer, A.~Ritz, and A.~Yarom,
``Parity-Violating Hydrodynamics in 2+1 Dimensions,''
JHEP \textbf{05}, 102 (2012),
\href{https://arxiv.org/abs/1112.4498}{arXiv:1112.4498}.

\bibitem{Banerjee2012}
N.~Banerjee, J.~Bhattacharya, S.~Bhattacharyya, S.~Jain, S.~Minwalla, and T.~Sharma,
``Constraints on Fluid Dynamics from Equilibrium Partition Functions,''
JHEP \textbf{09}, 046 (2012),
\href{https://arxiv.org/abs/1203.3544}{arXiv:1203.3544}.

\bibitem{SaremiSon2012}
O.~Saremi and D.~T.~Son,
``Hall viscosity from gauge/gravity duality,''
JHEP \textbf{04}, 091 (2012),
\href{https://arxiv.org/abs/1103.4851}{arXiv:1103.4851}.

\bibitem{ZhaoWang2016}
T.-Y.~Zhao and T.~Wang,
``Membrane paradigm of black holes in Chern-Simons modified gravity,''
JCAP \textbf{06}, 019 (2016),
\href{https://arxiv.org/abs/1512.01919}{arXiv:1512.01919}.

\bibitem{Marsot2023}
L.~Marsot, P.-M.~Zhang, M.~Chernodub, and P.~A.~Horvathy,
``Hall motions in Carroll dynamics,''
Phys.\ Rept.\ \textbf{1028}, 1 (2023),
\href{https://arxiv.org/abs/2212.02360}{arXiv:2212.02360}.

\bibitem{Marsot2022}
L.~Marsot, P.-M.~Zhang, and P.~A.~Horvathy,
``Anyonic spin-Hall effect on the Black Hole horizon,''
Phys.\ Rev.\ D \textbf{106}, L121503 (2022),
\href{https://arxiv.org/abs/2207.06302}{arXiv:2207.06302}.

\bibitem{Barnich2007}
G.~Barnich and G.~Comp\`ere,
``Classical central extension for asymptotic symmetries at null infinity in three
spacetime dimensions,''
Class.\ Quant.\ Grav.\ \textbf{24}, F15 (2007),
\href{https://arxiv.org/abs/gr-qc/0610130}{arXiv:gr-qc/0610130}.

\bibitem{Campoleoni2019}
A.~Campoleoni, L.~Ciambelli, C.~Marteau, P.~M.~Petropoulos, and K.~Siampos,
``Two-dimensional fluids and their holographic duals,''
Nucl.\ Phys.\ B \textbf{946}, 114692 (2019),
\href{https://arxiv.org/abs/1812.04019}{arXiv:1812.04019}.

\bibitem{deBoer2021}
J.~de~Boer, J.~Hartong, N.~A.~Obers, W.~Sybesma, and S.~Vandoren,
``Carroll symmetry, dark energy and inflation,''
Front.\ Phys.\ \textbf{10}, 810405 (2022),
\href{https://arxiv.org/abs/2110.02319}{arXiv:2110.02319}.

\bibitem{deBoer2023}
J.~de~Boer, J.~Hartong, N.~A.~Obers, W.~Sybesma, and S.~Vandoren,
``Carroll stories,''
JHEP \textbf{09}, 148 (2023),
\href{https://arxiv.org/abs/2307.06827}{arXiv:2307.06827}.

\bibitem{Bergshoeff2017}
E.~Bergshoeff, J.~Gomis, B.~Rollier, J.~Rosseel, and T.~ter~Veldhuis,
``Carroll versus Galilei Gravity,''
JHEP \textbf{03}, 165 (2017),
\href{https://arxiv.org/abs/1701.06156}{arXiv:1701.06156}.

\bibitem{WenZee1992}
X.~G.~Wen and A.~Zee,
``Shift and spin vector: New topological quantum numbers for the Hall fluids,''
Phys.\ Rev.\ Lett.\ \textbf{69}, 953 (1992).

\bibitem{Hoyos2014}
C.~Hoyos,
``Hall viscosity, topological states and effective theories,''
Int.\ J.\ Mod.\ Phys.\ B \textbf{28}, 1430007 (2014),
\href{https://arxiv.org/abs/1403.4739}{arXiv:1403.4739}.

\bibitem{deGroot1962}
S.~R.~de~Groot and P.~Mazur,
\textit{Non-Equilibrium Thermodynamics}
(North-Holland, Amsterdam, 1962).

\bibitem{GaneshanAbanov2017}
S.~Ganeshan and A.~G.~Abanov,
``Odd viscosity in two-dimensional incompressible fluids,''
Phys.\ Rev.\ Fluids \textbf{2}, 094101 (2017),
\href{https://arxiv.org/abs/1703.04522}{arXiv:1703.04522}.

\bibitem{Henneaux2021}
M.~Henneaux and P.~Salgado-Rebolledo,
``Carroll contractions of Lorentz-invariant theories,''
JHEP \textbf{11}, 180 (2021),
\href{https://arxiv.org/abs/2109.06708}{arXiv:2109.06708}.

\bibitem{Bergshoeff2023}
E.~A.~Bergshoeff, A.~Campoleoni, A.~Fontanella, L.~Mele, and J.~Rosseel,
``Carroll Fermions,''
SciPost Phys.\ \textbf{16}, 153 (2024),
\href{https://arxiv.org/abs/2312.00745}{arXiv:2312.00745}.

\bibitem{Geracie2014}
M.~Geracie, S.~Golkar, and M.~M.~Roberts,
``Hall viscosity, spin density, and torsion,''
\href{https://arxiv.org/abs/1410.2574}{arXiv:1410.2574}.

\bibitem{Bagchi2023magic}
A.~Bagchi, A.~Banerjee, R.~Basu, M.~Islam, and S.~Mondal,
``Magic Fermions: Carroll and Flat Bands,''
JHEP \textbf{03}, 227 (2023),
\href{https://arxiv.org/abs/2211.11640}{arXiv:2211.11640}.

\bibitem{KaminskiMoroz2014}
M.~Kaminski and S.~Moroz,
``Non-Relativistic Parity-Violating Hydrodynamics in Two Spatial Dimensions,''
Phys.\ Rev.\ B \textbf{89}, 115418 (2014),
\href{https://arxiv.org/abs/1310.8305}{arXiv:1310.8305}.

\bibitem{Cotler2024}
J.~Cotler, K.~Jensen, S.~Prohazka, A.~Raz, M.~Riegler, and J.~Salzer,
``Quantizing Carrollian field theories,''
JHEP \textbf{10}, 049 (2024),
\href{https://arxiv.org/abs/2407.11971}{arXiv:2407.11971}.

\bibitem{Bruce2026}
A.~J.~Bruce,
``Frozen motion: why single Carrollian scalars cannot propagate,''
Class.\ Quant.\ Grav.\ \textbf{43}, 147001 (2026),
\href{https://arxiv.org/abs/2603.07081}{arXiv:2603.07081}.

\bibitem{HiscockLindblom1985}
W.~A.~Hiscock and L.~Lindblom,
``Generic instabilities in first-order dissipative relativistic fluid theories,''
Phys.\ Rev.\ D \textbf{31}, 725 (1985).

\bibitem{Pu2010}
S.~Pu, T.~Koide, and D.~H.~Rischke,
``Does stability of relativistic dissipative fluid dynamics imply causality?,''
Phys.\ Rev.\ D \textbf{81}, 114039 (2010),
\href{https://arxiv.org/abs/0907.3906}{arXiv:0907.3906}.

\bibitem{IsraelStewart1979}
W.~Israel and J.~M.~Stewart,
``Transient relativistic thermodynamics and kinetic theory,''
Annals Phys.\ \textbf{118}, 341 (1979).

\bibitem{HiscockLindblom1983}
W.~A.~Hiscock and L.~Lindblom,
``Stability and causality in dissipative relativistic fluids,''
Annals Phys.\ \textbf{151}, 466 (1983).

\bibitem{IshamKuchar1985}
C.~J.~Isham and K.~V.~Kucha\v{r},
``Representations of spacetime diffeomorphisms. I. Canonical parametrized field theories,''
Annals Phys.\ \textbf{164}, 288 (1985).

\bibitem{Ecker2024}
F.~Ecker, D.~Grumiller, M.~Henneaux, and P.~Salgado-Rebolledo,
``Carroll-invariant propagating fields,''
Phys.\ Rev.\ D \textbf{110}, L041901 (2024),
\href{https://arxiv.org/abs/2403.00544}{arXiv:2403.00544}.

\bibitem{MarkovichLubensky2021}
T.~Markovich and T.~C.~Lubensky,
``Odd Viscosity in Active Matter: Microscopic Origin and 3D Effects,''
Phys.\ Rev.\ Lett.\ \textbf{127}, 048001 (2021),
\href{https://arxiv.org/abs/2006.05662}{arXiv:2006.05662}.

\bibitem{Han2021}
M.~Han, M.~Fruchart, C.~Scheibner, S.~Vaikuntanathan, J.~J.~de~Pablo, and V.~Vitelli,
``Fluctuating hydrodynamics of chiral active fluids,''
Nature Phys.\ \textbf{17}, 1260 (2021),
\href{https://arxiv.org/abs/2002.07679}{arXiv:2002.07679}.

\bibitem{Fruchart2022}
M.~Fruchart, M.~Han, C.~Scheibner, and V.~Vitelli,
``The odd ideal gas: Hall viscosity and thermal conductivity from non-Hermitian kinetic theory,''
\href{https://arxiv.org/abs/2202.02037}{arXiv:2202.02037}.

\bibitem{JiaoYang}
Y.~Jiao and M.~Yang,
``Mesoscale simulation model for odd fluids,''
Phys.\ Rev.\ E \textbf{113}, 055102 (2026),
\href{https://arxiv.org/abs/2411.16212}{arXiv:2411.16212}.

\bibitem{FruchartReview2023}
M.~Fruchart, C.~Scheibner, and V.~Vitelli,
``Odd Viscosity and Odd Elasticity,''
Annu.\ Rev.\ Condens.\ Matter Phys.\ \textbf{14}, 471 (2023),
\href{https://doi.org/10.1146/annurev-conmatphys-040821-125506}{doi:10.1146/annurev-conmatphys-040821-125506}.

\bibitem{CaldeiraLeggett1983}
A.~O.~Caldeira and A.~J.~Leggett,
``Quantum tunnelling in a dissipative system,''
Annals Phys.\ \textbf{149}, 374 (1983).

\bibitem{Hoogerbrugge1992}
P.~J.~Hoogerbrugge and J.~M.~V.~A.~Koelman,
``Simulating Microscopic Hydrodynamic Phenomena with Dissipative Particle Dynamics,''
Europhys.\ Lett.\ \textbf{19}, 155 (1992).

\bibitem{EspanolWarren1995}
P.~Espa\~nol and P.~Warren,
``Statistical Mechanics of Dissipative Particle Dynamics,''
Europhys.\ Lett.\ \textbf{30}, 191 (1995).

\bibitem{ParikhWilczek1998}
M.~Parikh and F.~Wilczek,
``An Action for Black Hole Membranes,''
Phys.\ Rev.\ D \textbf{58}, 064011 (1998),
\href{https://arxiv.org/abs/gr-qc/9712077}{arXiv:gr-qc/9712077}.

\bibitem{KSS2003}
P.~Kovtun, D.~T.~Son, and A.~O.~Starinets,
``Holography and hydrodynamics: diffusion on stretched horizons,''
JHEP \textbf{10}, 064 (2003),
\href{https://arxiv.org/abs/hep-th/0309213}{arXiv:hep-th/0309213}.

\bibitem{KSS2005}
P.~Kovtun, D.~T.~Son, and A.~O.~Starinets,
``Viscosity in Strongly Interacting Quantum Field Theories from Black Hole Physics,''
Phys.\ Rev.\ Lett.\ \textbf{94}, 111601 (2005),
\href{https://arxiv.org/abs/hep-th/0405231}{arXiv:hep-th/0405231}.

\bibitem{IqbalLiu2009}
N.~Iqbal and H.~Liu,
``Universality of the hydrodynamic limit in AdS/CFT and the membrane paradigm,''
Phys.\ Rev.\ D \textbf{79}, 025023 (2009),
\href{https://arxiv.org/abs/0809.3808}{arXiv:0809.3808}.

\bibitem{Brigante2008}
M.~Brigante, H.~Liu, R.~C.~Myers, S.~Shenker, and S.~Yaida,
``Viscosity Bound Violation in Higher Derivative Gravity,''
Phys.\ Rev.\ D \textbf{77}, 126006 (2008),
\href{https://arxiv.org/abs/0712.0805}{arXiv:0712.0805}.

\bibitem{FischlerKundu2016}
W.~Fischler and S.~Kundu,
``Membrane Paradigm, Gravitational $\Theta$-Term and Gauge/Gravity Duality,''
JHEP \textbf{04}, 112 (2016),
\href{https://arxiv.org/abs/1512.01238}{arXiv:1512.01238}.

\bibitem{JackiwPi2003}
R.~Jackiw and S.-Y.~Pi,
``Chern-Simons Modification of General Relativity,''
Phys.\ Rev.\ D \textbf{68}, 104012 (2003),
\href{https://arxiv.org/abs/gr-qc/0308071}{arXiv:gr-qc/0308071}.

\bibitem{RathiShukla2026}
H.~Rathi and A.~Shukla,
``Carrollian axion electrodynamics,''
\href{https://arxiv.org/abs/2609.18791}{arXiv:2609.18791}.

\bibitem{Iso2026}
S.~Iso, P.~Jai-akson, and T.~Ozawa,
``Carrollian Flat Bands: Quantum Geometry and a Hierarchy of Immobility,''
\href{https://arxiv.org/abs/2611.37069}{arXiv:2611.37069}.

\bibitem{PSZ2016}
S.~Pasterski, A.~Strominger, and A.~Zhiboedov,
``New Gravitational Memories,''
JHEP \textbf{12}, 053 (2016),
\href{https://arxiv.org/abs/1502.06120}{arXiv:1502.06120}.

\bibitem{HuangMarsot2026}
F.~Huang and L.~Marsot,
``Statistical Physics of Planar Carroll Systems,''
\href{https://arxiv.org/abs/2606.23039}{arXiv:2606.23039}.

\end{thebibliography}
\end{document}